\documentclass[aip,jcp,amsmath,amssymb,reprint,floatfix]{revtex4-2}

\usepackage[T1]{fontenc}
\usepackage{graphicx}\usepackage{float}
\usepackage{bm}
\usepackage{physics}
\usepackage{mathtools}
\usepackage{booktabs}
\usepackage{multirow}

\usepackage[hidelinks]{hyperref}

\newcommand{\ii}{\mathrm{i}}
\newcommand{\ee}{\mathrm{e}}
\newcommand{\kb}{k_{\mathrm B}}
\newcommand{\Mnoise}{\mathcal{M}_{\mathbf z^*}}

\begin{document}\raggedbottom

\title{Size-invariant simulation of third-order nonlinear optical response in mesoscale molecular aggregates}

\author{Tarun Gera}
\author{Alexia Hartzell}
\author{Nicholas Covalsen}
\author{Doran I. G. B. Raccah}
\email{doran.raccah@utexas.edu}
\affiliation{Department of Chemistry, The University of Texas at Austin, Austin, Texas 78712, USA}

\begin{abstract}
We combine the dyadic adaptive hierarchy of pure states (DadHOPS) with excitation-operator decomposition and Monte Carlo sampling to calculate the third-order optical response of mesoscale molecular aggregates.
By exploiting the cancellation among ground-state bleach (GSB), stimulated emission (SE), and excited-state absorption (ESA), we can construct the total response by restricting successive excitations to a finite region around the first excitation while retaining the full system--bath dynamics.
In this formalism, at fixed waiting time, the average computational cost per trajectory becomes size invariant with the number of molecules in the aggregate.
The number of trajectories required to achieve a fixed statistical precision, however, can continue to increase with system size for long waiting times.
Therefore, at long waiting times, we introduce a factorization of the third-order response that separates the initial optical coherence from the subsequent system--bath dynamics.
We exploit the localization of individual stochastic wave functions to sample the third excitation for the ESA and GSB components in the vicinity of the most populated pigment on each trajectory, which we refer to as self-guided sampling.
For a waiting time of 1~ps and a detection interval of 300~fs, increasing the chain length from 10 to 80 pigments increases the relative variance of the paired GSB--ESA response by a factor of 22 for uniform sampling, while for self-guided sampling the relative variance remains unchanged.
Thus, by exploiting the locality of individual stochastic wave functions, we can achieve $\mathcal{O}(1)$ scaling for the calculation of 2D electronic spectra at fixed statistical precision.
\end{abstract}

\maketitle

\section{Introduction}

Third-order optical spectroscopies, such as transient absorption and two-dimensional electronic spectroscopy (2DES), track the flow of excitation energy through molecular aggregates, from photosynthetic antennas to organic semiconductors.\cite{Abramavicius2009,Brixner2017}
2DES has become a widely used probe of energy transfer because it correlates excitation and detection frequencies as a function of the waiting time, thereby separating transfer pathways that overlap in the congested first-order spectra of heterogeneous materials.\cite{Jonas2003,Cho2008,Mukamel1995} However, interpreting third-order spectra, particularly for processes with contested mechanisms,\cite{Engel2007,Christensson2012,Tiwari2013,Duan2017,Jonas2018,Blau2018,Cao2020} relies on a careful comparison between experimental and simulated lineshapes, for which a correct description of the quantum effects of the vibrational bath, including system--bath entanglement, can be essential.

Mesoscale aggregates, in which excited-state processes extend over hundreds of nanometers to micrometers and involve thousands of pigments,\cite{Amarnath2016,Caram2016,Sneyd2021} pose a long-standing challenge for simulations of third-order spectra that retain system--bath entanglement and bath memory.\cite{Hein2012,Kreisbeck2014,Kramer2018,Zhong2024} A time-resolved third-order spectrum records how the excitation and its vibrational environment evolve between three successive interactions with light, with the environment carrying a memory of each interaction. A simulation must therefore follow the coupled electronic and vibrational dynamics through the whole sequence of light--matter interactions, including periods in which light excites an aggregate that is already excited and two excitations are present at once. In an aggregate of a thousand pigments, two excitations can be placed in about half a million ways. As a result, the number of states that a direct simulation of the third-order response must follow grows as the square of the number of pigments.

Approximate theories make large aggregates tractable by simplifying the description of the bath within a particular parameter regime. Redfield theory treats the system--bath coupling perturbatively and is accurate when that coupling is weak compared with the electronic coupling between pigments.\cite{Redfield1957,YangFleming2002} F\"orster and multichromophoric F\"orster theories treat the electronic coupling perturbatively and are accurate in the opposite limit.\cite{Forster1948,Scholes2003,Sumi1999,JangNewtonSilbey2004} Polaron-transformed theories extend the Redfield and F\"orster descriptions to intermediate coupling.\cite{JangChengReichmanEaves2008,McCutcheonNazir2011} Mixed quantum--classical simulations based on the numerical integration of the Schr\"odinger equation (NISE) treat the vibrations as classical fluctuations of the pigment energies and enable routine calculation of two-dimensional spectra for large aggregates.\cite{LiangJansen2012,Jansen2021} NISE neglects the response of the bath to the excitation, so the electronic populations relax toward an infinite-temperature distribution and reorganization is absent unless corrections are added.\cite{Jansen2018} In mean-field (Ehrenfest) dynamics, where the classical bath does respond to the excitation, the electronic system instead equilibrates above the bath temperature,\cite{ParandekarTully2005,ParandekarTully2006} so both treatments recover thermal equilibrium only at high temperature. Each approximation is accurate within its own regime, but many molecular aggregates, including photosynthetic light-harvesting complexes, lie in an intermediate regime in which the electronic coupling, reorganization energy, and bath relaxation rate are comparable.\cite{IshizakiFleming2009,IshizakiFleming2009b}

Formally exact methods make no assumption about the parameter regime: they retain system--bath entanglement and bath memory within a numerical scheme that can be systematically converged to the exact dynamics. A variety of formally exact methods have been developed, including the hierarchical equations of motion (HEOM),\cite{TanimuraKubo1989,IshizakiTanimura2005,Tanimura2020} the hierarchy of pure states (HOPS),\cite{Suess2014} quasi-adiabatic propagator path integrals,\cite{MakriMakarov1995,MakriMakarov1995II} tensor-network influence functionals,\cite{Strathearn2018} and the multilayer multiconfiguration time-dependent Hartree method (ML-MCTDH).\cite{WangThoss2003,WangThoss2008} Two-dimensional electronic spectra have been calculated with HEOM,\cite{Chen2011,Hein2012} HOPS,\cite{ZhangEisfeld2016,Chen2022} and process tensors.\cite{deWit2025} Converging formally exact methods for non-linear spectroscopy of large aggregates, however, is computationally intractable.\cite{Tanimura2020,Chen2022}

In the third-order response of a molecular aggregate, contributions in which light interacts with two groups of pigments that neither exchange excitation nor share a vibrational bath cancel exactly.\cite{Falvo2009,Mukamel2000} A third-order signal is the signed sum of three kinds of contribution: ground-state bleach (GSB), in which the aggregate is in its ground state during the waiting time; stimulated emission (SE), in which it is excited during the waiting time and the third interaction creates a coherence between the excited and ground states; and excited-state absorption (ESA), in which the third interaction creates a coherence between singly and doubly excited states, and which enters with the opposite sign.\cite{Mukamel1995,Mukamel2000} Spano and Mukamel showed that, off resonance, the terms of the third-order susceptibility that grow as $N^2$ interfere destructively, leaving a response that scales like that of $N$ independent monomers,\cite{SpanoMukamel1989} and later work traced the remaining cooperative response to exciton scattering.\cite{LeegwaterMukamel1992,Abramavicius2009} For uncoupled chromophores the cancellation is exact and appears pathway by pathway: cross-peak contributions from GSB and SE cancel against corresponding ESA contributions, and the cross peaks of the two-dimensional spectrum vanish.\cite{Cho2005,Mukamel2000} The nonlinear exciton equations build the cancellation among GSB, SE, and ESA into the equations of motion, but treat exciton--phonon scattering perturbatively\cite{ChernyakZhangMukamel1998,Abramavicius2009} or with a classical bath.\cite{Falvo2009}

Doorway--window methods lower the cost of the response by replacing the state prepared by the first two interactions (the doorway) with excitation populations that are transferred during the waiting time and then probed by the third interaction and detection (the window).\cite{YanMukamel1990} Zhang et al.\ extended the doorway--window representation to exciton migration;\cite{ZhangMeierChernyakMukamel1998} Yang and Fleming described transfer during the waiting time as incoherent hopping;\cite{YangFleming1999} and coarse-grained 2DES couples the doorway and window functions of weakly coupled segments through multichromophoric F\"orster rate equations.\cite{Zhong2024,GonzalezMigoniJansen2026} In each case, the waiting-time dynamics are treated with perturbative or Markovian equations of motion (modified Redfield theory, F\"orster hopping or rate equations), which share the regime limits of the approximate theories discussed above.

Here, we present a framework for calculating third-order spectra of large molecular aggregates that exploits the cancellation among GSB, SE, and ESA while retaining a formally exact description of the system--bath dynamics. At fixed waiting time, the average propagation cost per trajectory becomes independent of aggregate size for sufficiently large aggregates. At long waiting times, we further exploit the localization of individual stochastic wave functions to construct a sampling scheme that preserves the $\mathcal{O}(1)$ scaling of the total spectral calculation at fixed statistical precision.

Our method builds on the locality of the system wave function in the non-Markovian quantum state diffusion (NMQSD) formalism\cite{DiosiStrunz1997,DiosiGisinStrunz1998} as expressed within HOPS, which represents non-Markovian system--bath dynamics with stochastic wave functions coupled to a hierarchy of auxiliary wave functions.\cite{Suess2014} Adaptive HOPS constructs a local basis of pigment states and auxiliary wave functions that each trajectory needs at each time step to keep the error in the time derivative below a user-selected bound; once the aggregate is larger than the delocalization extent of the exciton, the cost of propagating a localized excitation no longer grows with aggregate size.\cite{Varvelo2021} The adaptive approach has been extended to dynamics with several excitations\cite{Citty2024} and Peierls-type vibrations.\cite{LyndRaccah2025} Optical response functions require interactions on both sides of the density matrix: dyadic HOPS propagates the two sides together in a doubled Hilbert space,\cite{ChenBennettEisfeld2022,Chen2022} and dyadic adaptive HOPS (DadHOPS) brings the adaptive basis to response functions.\cite{Gera2023} Excitation-operator decomposition (EOD) writes the collective transition dipole as a sum over clusters of pigments, and with Monte Carlo sampling over the clusters it has made the cost of linear absorption\cite{Gera2023} and fluorescence\cite{Gera2025} calculations for mesoscale aggregates independent of aggregate size.

For third-order spectra, EOD labels each GSB, SE, and ESA contribution by the clusters on which light acts. When two clusters neither exchange excitation nor share a bath, contributions with interactions on both clusters factorize into products of linear responses and cancel among GSB, SE, and ESA.\cite{Cho2005,Mukamel2000} The third-order response therefore comes only from contributions in which light acts on clusters that exchange excitation or share a bath, which we call local contributions. To capture the local contributions in coupled aggregates, we restrict the later excitations to a window of pigments around the first excitation and widen the window until the total spectrum converges, so the window, not the aggregate size, controls the computational cost of each response. Because the window must cover the distance the excitation travels during the waiting time, the window widens, and the cost of each trajectory grows, as the waiting time increases.

At long waiting times, we introduce an approximate factorization of the third-order response that separates the initial optical coherence from the subsequent system--bath dynamics. As the correlations between the first and last coherence intervals decay, GSB approaches a product of linear responses,\cite{YanMukamel1991,YangFleming1999} whereas SE and ESA approach linear conditional products. In a linear conditional product, the linear response of each first-excitation pigment multiplies a conditional response that begins with the excitation on that pigment and its bath in ground-state equilibrium. Both factorizations follow from a doorway--window description\cite{YanMukamel1990} in which the doorway is projected onto a single pigment. Whereas Zhang et al.\ and coarse-grained 2DES propagate the projected populations using master or rate equations,\cite{ZhangMeierChernyakMukamel1998,Zhong2024,GonzalezMigoniJansen2026} we retain a formally exact description of the system--bath dynamics throughout the waiting and detection intervals, including coherent transfer, the dynamic Stokes shift, and bath relaxation.

The factorization allows us to exploit the localization of individual stochastic wave functions during the waiting time to construct an efficient sampling scheme. Although the ensemble-averaged excitation can spread over many pigments during the waiting time, the excitation in each stochastic trajectory can remain localized. We introduce a self-guided sampling scheme in which the window of pigments excited by the third interaction in ESA is centered on the most populated pigment in each trajectory at the end of the waiting time. Consequently, the width of the interaction window is determined by the spatial extent of the excitation in an individual trajectory, rather than by the distance the excitation has traveled during the waiting time. As a result, the interaction window can remain small even when energy transfer occurs over mesoscopic distances.

\section{Theoretical framework}

\subsection{Open-system Hamiltonian}
\label{sec:hamiltonian}

We describe a molecular aggregate as an open quantum system with material Hamiltonian,
\begin{equation}
\hat H_{\mathrm M}=\hat H_{\mathrm S}+\hat H_{\mathrm B}+\hat H_{\mathrm{SB}},
\label{eq:material-hamiltonian}
\end{equation}
where $\hat H_{\mathrm S}$, $\hat H_{\mathrm B}$, and
$\hat H_{\mathrm{SB}}$ describe the electronic states of the aggregate, the bath, and the system--bath
coupling, respectively. For an aggregate of $N$ two-level pigments ($\ket{g_n}$ and $\ket{e_n}$), we
take the system Hamiltonian to be
\begin{equation}
\hat H_{\mathrm S}
=
\sum_{n=1}^{N}\epsilon_n
\hat\sigma_n^\dagger\hat\sigma_n
+
\sum_{n=1}^{N}\sum_{\substack{m=1\\m\ne n}}^{N}
J_{nm}\hat\sigma_n^\dagger\hat\sigma_m,
\label{eq:system-hamiltonian}
\end{equation}

with raising (lowering) operator
$\hat\sigma_n^\dagger=\ketbra{e_n}{g_n}$ ($\hat\sigma_n=\ketbra{g_n}{e_n}$). The global ground state
is $\ket{g}=\prod_n\ket{g_n}$, the one-exciton states are
$\ket{n}=\hat\sigma_n^\dagger\ket{g}$, and the two-exciton states are
$\ket{nm}=\hat\sigma_n^\dagger\hat\sigma_m^\dagger\ket{g}$ with $n<m$.
Here $\epsilon_n$ is the excitation energy of pigment $n$, and
$J_{mn}=J_{nm}^*$ is the coupling between pigments. The electronic energy
of the global ground state is set to zero.
Each pigment holds at most one excitation (the hard-core limit), and the two-exciton states use the same site energies and couplings, with no biexciton shift.
Each pigment couples to an independent harmonic bath through
\begin{equation}
    \hat H_{\mathrm{SB}}=\sum_{n=1}^{N}\hat L_n\sum_{q_n}\Lambda_{q_n}
\left(\hat b_{q_n}^\dagger+\hat b_{q_n}\right),
\label{eq:system-bath-hamiltonian}
\end{equation}
with bath Hamiltonian
\begin{equation}
    \hat H_{\mathrm B}=\sum_{n=1}^{N}\sum_{q_n}\hbar\omega_{q_n}
\hat b_{q_n}^\dagger\hat b_{q_n},\label{eq:bath-hamiltonian}
\end{equation}
where $q_n$ labels a bath oscillator associated with pigment $n$, $\omega_{q_n}$ is its angular frequency, and $\hat b_{q_n}^\dagger$ and $\hat b_{q_n}$ create and annihilate a quantum of that oscillator. The real coefficient $\Lambda_{q_n}$ is its system--bath coupling strength, and $\hat L_n=\hat\sigma_n^\dagger\hat\sigma_n$ is the electronic occupation operator of pigment $n$.

Before the first light-matter interaction, we assume that the aggregate is in its electronic ground state $\ket{g}$. Because $\hat H_{\mathrm{SB}}$ vanishes in $\ket{g}$, the equilibrium state of the system and bath within the electronic ground-state manifold is exactly $\ketbra{g}{g}\otimes\hat\rho_{\mathrm B}$, where $\hat\rho_{\mathrm B}$ is the thermal equilibrium state of the bath at temperature $T$. Introducing the spectral density
$\kappa_n(\omega)=\pi\sum_{q_n}|\Lambda_{q_n}|^2\delta(\omega-\omega_{q_n})$,
 the bath correlation function at inverse temperature $\beta=(\kb T)^{-1}$ is
\begin{align}
\alpha_n(t)&=\frac{1}{\pi}\int_0^\infty d\omega\,\kappa_n(\omega)
\Bigg[\coth\left(\frac{\beta\hbar\omega}{2}\right)\cos(\omega t)
\nonumber\\
&\hspace{8em}-\ii\sin(\omega t)\Bigg].
\label{eq:bath-correlation}
\end{align}
To construct the hierarchy of pure states (Sec.~\ref{sec:Dyadic_HOPS}), we express the bath correlation function as a finite sum of exponentials,
\begin{equation}
\alpha_n(t)=\sum_{j_n=1}^{N_{\mathrm{mode}}}g_{n,j_n}
\exp\left(-\gamma_{n,j_n}t/\hbar\right),
\label{eq:bcf-exponential}
\end{equation}
where $j_n$ labels the $N_{\mathrm{mode}}$ exponential terms retained for pigment $n$, $g_{n,j_n}$ is a correlation-function amplitude with units of energy squared, and $\gamma_{n,j_n}$ is a complex energy parameter. In the calculations below, we use the high-temperature Drude--Lorentz approximation, in which $\kappa_n(\omega)=2\lambda_n\gamma_n\hbar^2\omega/(\hbar^2\omega^2+\gamma_n^2)$ and the correlation function keeps one exponential term per pigment,\[\alpha_n(t)\simeq\lambda_n\left(\frac{2}{\beta}-\ii\gamma_n\right)\exp(-\gamma_n t/\hbar),\qquad t\geq0,\]where $\lambda_n$ is the reorganization energy and $\hbar/\gamma_n$ is the bath relaxation time.

\subsection{Light--matter interaction}

In third-order nonlinear spectroscopy, the aggregate interacts with three classical electric fields through the electric-dipole Hamiltonian
\begin{equation}
\hat H_{\mathrm{int}}(t)=-\hat{\bm\mu}\cdot\mathbf E(\mathbf r,t).
\label{eq:light-matter-hamiltonian}
\end{equation}
We write the field as
\begin{equation}
\mathbf E(\mathbf r,t)=\sum_{\alpha=1}^{3}\left[
\bm\epsilon_\alpha E_\alpha(t)
\ee^{\ii\mathbf k_\alpha^{\mathrm{opt}}\cdot\mathbf r-\ii\omega_\alpha t}
+\mathrm{c.c.}\right],
\label{eq:incident-fields}
\end{equation}
where $E_\alpha(t)$, $\bm\epsilon_\alpha$, $\mathbf k_\alpha^{\mathrm{opt}}$, and $\omega_\alpha$ are the envelope, polarization, wave vector, and carrier frequency of pulse $\alpha$. We work in the impulsive limit and replace each envelope by a delta function at its interaction time.

The collective transition dipole of the aggregate sums the transition dipoles $\bm\mu_n$ of the pigments,
\begin{equation}
\hat{\bm\mu}=\sum_{n=1}^{N}\bm\mu_n
\left(\hat\sigma_n^\dagger+\hat\sigma_n\right)
\equiv \hat{\bm\mu}^{+}+\hat{\bm\mu}^{-}.
\label{eq:collective-dipole}
\end{equation}For pulse polarization $\bm\epsilon_\alpha$, we define the scalar transition operators
\begin{align}\hat V_\alpha^+&=\hat{\bm\mu}^{+}\cdot\bm\epsilon_\alpha,
&\hat V_\alpha^-&=(\hat V_\alpha^+)^\dagger,
\label{eq:transition-operators}
\end{align}
The detected polarization $\bm\epsilon_S$ defines $\hat V_S^\pm$ in the same way.

\subsection{Third-order response functions}

For weak incident fields, the third-order polarization is obtained by expanding perturbatively in $\hat H_{\mathrm{int}}$ to third order.\cite{Mukamel1995} To display the polarization contractions explicitly, let $a$ denote the signal field and $b,c,d$ the three pulses, then
\begin{align}
P_a^{(3)}(t)&=\left(\frac{\ii}{\hbar}\right)^3
\sum_{bcd}\int_0^\infty dt_3\int_0^\infty dt_2\int_0^\infty dt_1
\nonumber\\
&\quad\times S_{abcd}^{(3)}(t_3,t_2,t_1)
E_b(\mathbf r,t-t_3)\nonumber\\
&\quad\times E_c(\mathbf r,t-t_3-t_2)
E_d(\mathbf r,t-t_3-t_2-t_1).
\label{eq:third-order-polarization}
\end{align}
The material response is given by the trace over the nested commutator\cite{Mukamel1995,Cho2008}
\begin{align}
S_{abcd}^{(3)}(t_3,t_2,t_1)
&=\Tr\Big\{\hat\mu_a(\tau_3)
\big[\hat\mu_b(\tau_2),\nonumber\\
&\qquad[\hat\mu_c(\tau_1),[\hat\mu_d(0),\hat\rho_0]]\big]\Big\}.
\label{eq:nested-response}
\end{align}
Here $t_1$, $t_2$, and $t_3$ are the coherence, waiting, and detection intervals, respectively, and $\tau_1=t_1$, $\tau_2=t_1+t_2$, and $\tau_3=t_1+t_2+t_3$ are cumulative times. Every Heisenberg operator evolves under the full material Hamiltonian,
\begin{equation}
\hat A(t)=\ee^{\ii\hat H_{\mathrm M}t/\hbar}\,\hat A\,
\ee^{-\ii\hat H_{\mathrm M}t/\hbar}.
\label{eq:heisenberg-operator}
\end{equation}
The initial density matrix $\hat\rho_0$ in Eq.~\eqref{eq:nested-response} is the equilibrium state of Sec.~\ref{sec:hamiltonian},
\begin{equation}
\hat\rho_0=\ketbra{g}{g}\otimes\hat\rho_{\mathrm B},
\qquad
\hat\rho_{\mathrm B}=\frac{\ee^{-\beta\hat H_{\mathrm B}}}
{\Tr_{\mathrm B}[\ee^{-\beta\hat H_{\mathrm B}}]}.
\label{eq:initial-density}
\end{equation}
Below, the pathway responses are contracted with the specified pulse and detection polarizations, and their time arguments are consistently ordered as $(t_1,t_2,t_3)$.

Under the rotating-wave approximation, the rephasing signal emitted along
$\mathbf k_{\mathrm{rp}}^{\mathrm{opt}}=-\mathbf k_1^{\mathrm{opt}}+\mathbf k_2^{\mathrm{opt}}+\mathbf k_3^{\mathrm{opt}}$ is
\begin{equation}
S^{(\mathrm{rp})}=R^{(\mathrm I)}+R^{(\mathrm{II})}-R^{(\mathrm{III})},
\label{eq:rephasing-sum}
\end{equation}
where
\begin{align}
R^{(\mathrm I)}&=\left\langle
\hat V_1^-(0)\hat V_2^+(\tau_1)\hat V_S^-(\tau_3)\hat V_3^+(\tau_2)
\right\rangle,\label{eq:gsb-response}\\
R^{(\mathrm{II})}&=\left\langle
\hat V_1^-(0)\hat V_3^+(\tau_2)\hat V_S^-(\tau_3)\hat V_2^+(\tau_1)
\right\rangle,\label{eq:se-response}\\
R^{(\mathrm{III})}&=\left\langle
\hat V_1^-(0)\hat V_S^-(\tau_3)\hat V_3^+(\tau_2)\hat V_2^+(\tau_1)
\right\rangle.\label{eq:esa-response}
\end{align}
Here $R^{(\mathrm I)}$, $R^{(\mathrm{II})}$, and $R^{(\mathrm{III})}$ are the GSB, SE, and ESA pathways, respectively; $\langle\cdots\rangle=\Tr[(\cdots)\hat\rho_0]$; and the minus sign of ESA follows from the perturbative commutator expansion. For the nonrephasing direction $\mathbf k_{\mathrm{nr}}^{\mathrm{opt}}=\mathbf k_1^{\mathrm{opt}}-\mathbf k_2^{\mathrm{opt}}+\mathbf k_3^{\mathrm{opt}}$, the corresponding sum is
\begin{equation}
S^{(\mathrm{nr})}=R^{(\mathrm{IV})}+R^{(\mathrm V)}-R^{(\mathrm{VI})},
\label{eq:nonrephasing-sum}
\end{equation}
with GSB, SE, and ESA contributions
\begin{align}
R^{(\mathrm{IV})}&=\left\langle
\hat V_S^-(\tau_3)\hat V_3^+(\tau_2)\hat V_2^-(\tau_1)\hat V_1^+(0)
\right\rangle,\label{eq:nr-gsb-response}\\
R^{(\mathrm V)}&=\left\langle
\hat V_2^-(\tau_1)\hat V_3^+(\tau_2)\hat V_S^-(\tau_3)\hat V_1^+(0)
\right\rangle,\label{eq:nr-se-response}\\
R^{(\mathrm{VI})}&=\left\langle
\hat V_2^-(\tau_1)\hat V_S^-(\tau_3)\hat V_3^+(\tau_2)\hat V_1^+(0)
\right\rangle.\label{eq:nr-esa-response}
\end{align}
The frequency-domain rephasing spectrum is
\begin{align}
S^{(\mathrm{rp})}(\omega_1,t_2,\omega_3)&=\Re\Bigg\{\int_0^\infty dt_1\int_0^\infty dt_3
\nonumber\\
&\quad\times\ee^{-\ii\omega_1t_1+\ii\omega_3t_3}
S^{(\mathrm{rp})}(t_1,t_2,t_3)\Bigg\},
\label{eq:rephasing-fourier}
\end{align}
and, with a common phase convention, the absorptive combination is
\begin{align}
S_{\mathrm{abs}}(\omega_1,t_2,\omega_3)&=\Re\Bigg\{\int_0^\infty dt_1\int_0^\infty dt_3\,
\ee^{\ii\omega_3t_3}\nonumber\\
&\quad\times\Big[\ee^{-\ii\omega_1t_1}S^{(\mathrm{rp})}(t_1,t_2,t_3)
\nonumber\\
&\qquad+\ee^{\ii\omega_1t_1}S^{(\mathrm{nr})}(t_1,t_2,t_3)\Big]\Bigg\}.
\label{eq:absorptive-fourier}
\end{align}
\subsection{Dyadic HOPS}\label{sec:Dyadic_HOPS}

We use the dyadic hierarchy of pure states (dyadic HOPS) method\cite{ChenBennettEisfeld2022,Chen2022} to evaluate each multi-time response as a stochastic average over trajectories in the doubled Hilbert space $\widetilde{\mathcal H}_{\mathrm S}=\mathcal H_{\mathrm S}\oplus\mathcal H_{\mathrm S}$, enabling formally exact non-Markovian dynamics.
In dyadic HOPS, a dyadic state is defined as
\begin{equation}
\ket{\widetilde\psi (t,\mathbf z^*)}=\begin{pmatrix}\ket{\psi_{\mathrm K}(t,\mathbf z^*)}\\[2pt]\ket{\psi_{\mathrm B}(t,\mathbf z^*)}\end{pmatrix},
\label{eq:dyadic-state}
\end{equation}
where $\mathbf z^*=\{z_{n,t}^*\}$ denotes a realization of the stochastic processes driving the dynamics, and K and B denote the ket and bra branches, respectively, both represented as column wave functions. At $t=0$, the initial wave function is $\ket{\widetilde\phi_0}=\frac{1}{\sqrt{2}}(\ket g,\ket g)^{\mathsf T}$. The system operators in the dyadic representation are
\begin{equation}
\widetilde H_{\mathrm S}=\begin{pmatrix}\hat H_{\mathrm S}&0\\0&\hat H_{\mathrm S}\end{pmatrix},
\qquad
\widetilde L_n=\begin{pmatrix}\hat L_n&0\\0&\hat L_n\end{pmatrix}.
\label{eq:dyadic-system-operators}
\end{equation}
The $j$th light--matter interaction for pathway $p$ in the dyadic representation is
\begin{equation}
\widetilde V_j^{(p)}=\begin{pmatrix}
\hat v_{j,\mathrm K}^{(p)}&0\\0&\hat v_{j,\mathrm B}^{(p)}
\end{pmatrix},
\label{eq:dyadic-interactions}
\end{equation}
and Table~\ref{tab:dyadic-branch-operators} specifies the active block and the identity block for each pathway. The B blocks act on $\ket{\psi_{\mathrm B}}$ and are therefore conjugate to the operators acting from the right on the density matrix.
\begin{table}[!htbp]
\centering
\setlength{\tabcolsep}{4pt}
\renewcommand{\arraystretch}{1.15}
\begin{tabular}{c cc cc cc}
\toprule
&\multicolumn{2}{c}{$j=1$}&\multicolumn{2}{c}{$j=2$}&\multicolumn{2}{c}{$j=3$}\\
$p$&K&B&K&B&K&B\\
\midrule
I   &$\mathbb I$&$\hat V_1^+$&$\mathbb I$&$\hat V_2^-$&$\hat V_3^+$&$\mathbb I$\\
II  &$\mathbb I$&$\hat V_1^+$&$\hat V_2^+$&$\mathbb I$&$\mathbb I$&$\hat V_3^-$\\
III &$\mathbb I$&$\hat V_1^+$&$\hat V_2^+$&$\mathbb I$&$\hat V_3^+$&$\mathbb I$\\
IV  &$\hat V_1^+$&$\mathbb I$&$\hat V_2^-$&$\mathbb I$&$\hat V_3^+$&$\mathbb I$\\
V   &$\hat V_1^+$&$\mathbb I$&$\mathbb I$&$\hat V_2^+$&$\mathbb I$&$\hat V_3^-$\\
VI  &$\hat V_1^+$&$\mathbb I$&$\mathbb I$&$\hat V_2^+$&$\hat V_3^+$&$\mathbb I$\\
\bottomrule
\end{tabular}
\caption{Blocks $\hat v_{j,\mathrm K}^{(p)}$ and $\hat v_{j,\mathrm B}^{(p)}$ in Eq.~\eqref{eq:dyadic-interactions}, acting on the two column wave functions. I--III are rephasing GSB, SE, and ESA; IV--VI are their nonrephasing counterparts.}
\label{tab:dyadic-branch-operators}
\end{table}
The remaining (fourth) interaction is included via the dyadic detection operator
\begin{equation}
\widetilde V_S^-=\begin{pmatrix}0&0\\\hat V_S^-&0\end{pmatrix},
\label{eq:dyadic-signal-operator}
\end{equation}
so that $
\bra{\widetilde\psi}\widetilde V_S^-\ket{\widetilde\psi}
=\bra{\psi_{\mathrm B}}\hat V_S^-\ket{\psi_{\mathrm K}}.$

We propagate the dynamics using dyadic HOPS, in which the physical dyadic wave function is accompanied by a hierarchy of auxiliary wave functions that encode bath memory. Using the exponential bath-correlation expansion in Eq.~\eqref{eq:bcf-exponential}, the normalized dyadic HOPS equation of motion\cite{ChenBennettEisfeld2022} is
\begin{align}
\hbar\partial_t\ket{\widetilde\psi_t^{(\boldsymbol\nu)}}
&=\left(-\ii\widetilde H_{\mathrm S}-\boldsymbol\nu\cdot\bm\gamma-\Gamma_t\right)
\ket{\widetilde\psi_t^{(\boldsymbol\nu)}}\nonumber\\
&+\sum_n\widetilde L_n(z_{n,t}^*+\xi_{n,t})
\ket{\widetilde\psi_t^{(\boldsymbol\nu)}}\nonumber\\
&+\sum_{n,j_n}\nu_{n,j_n}\gamma_{n,j_n}\widetilde L_n
\ket{\widetilde\psi_t^{(\boldsymbol\nu-\mathbf e_{n,j_n})}}\nonumber\\
&-\sum_{n,j_n}\frac{g_{n,j_n}}{\gamma_{n,j_n}}
\left(\widetilde L_n^\dagger-\langle\widetilde L_n^\dagger\rangle_t\right)
\ket{\widetilde\psi_t^{(\boldsymbol\nu+\mathbf e_{n,j_n})}}.
\label{eq:dyadic-hops}\end{align}
Here $z_{n,t}^*$ are zero-mean complex Gaussian stochastic processes with correlations $\Mnoise\{z_{n,t}z_{m,s}\}=0$ and $\Mnoise\{z_{n,t}z_{m,s}^*\}=\delta_{nm}\alpha_n(t-s)$, where $\Mnoise$ denotes the noise-ensemble average. For the high-temperature Drude--Lorentz correlation function, the noise spectrum is negative for $\hbar\omega<-2\kb T$; as in MesoHOPS, we set this negative part to zero when generating the noise.\cite{Citty2024}
The multi-index $\boldsymbol\nu=\{\nu_{n,j_n}\}$ labels the wave functions in the hierarchy, $\mathbf e_{n,j_n}$ raises the occupation of mode $(n,j_n)$ by one, and $\bm\gamma=\{\gamma_{n,j_n}\}$. The zeroth tier corresponds to the physical wave function $\ket{\widetilde\psi_t^{(\mathbf 0)}}$, while the higher tiers correspond to auxiliary wave functions. The hierarchy cutoff $\nu_{\max}$ limits the tier $|\boldsymbol\nu|=\sum_{n,j_n}\nu_{n,j_n}$ to $|\boldsymbol\nu|\leq \nu_{\max}$. The drift and dyadic expectation are
\begin{align}
\xi_{n,t}&=\frac{1}{\hbar}\int_0^t ds\,\alpha_n^*(t-s)
\langle\widetilde L_n^\dagger\rangle_s,\nonumber\\
\langle\widetilde L_n^\dagger\rangle_t&=
\bra{\widetilde\psi_t^{(\mathbf 0)}}\widetilde L_n^\dagger
\ket{\widetilde\psi_t^{(\mathbf 0)}}.
\label{eq:dyadic-drift}
\end{align}
The stochastic normalization factor
\begin{align}
\Gamma_t=\operatorname{Re}\Bigl\{&\sum_n (z_{n,t}^*+\xi_{n,t})\langle\widetilde L_n\rangle_t\nonumber\\
&-\sum_{n,j_n}\frac{g_{n,j_n}}{\gamma_{n,j_n}}
\bra{\widetilde\psi_t^{(\mathbf 0)}}
\bigl(\widetilde L_n^\dagger-\langle\widetilde L_n^\dagger\rangle_t\bigr)
\ket{\widetilde\psi_t^{(\mathbf e_{n,j_n})}}\Bigr\}
\label{eq:dyadic-normalization-correction}
\end{align}
maintains the unit norm of the physical tier. We use triangular truncation, $\sum_{n,j_n}\nu_{n,j_n}\le \nu_{\max}$,\cite{Suess2014} and adaptive electronic and auxiliary bases controlled by derivative-error tolerances $\delta_s$ and $\delta_a$.\cite{Varvelo2021,Citty2024} This adaptive implementation is termed DadHOPS.\cite{Gera2023}

Each light--matter interaction acts on the whole hierarchy. We collect the physical and auxiliary wave functions of a trajectory into $\ket{\widetilde\Psi}=\{\ket{\widetilde\psi^{(\boldsymbol\nu)}}\}$. Before the first interaction, the hierarchy $\ket{\widetilde\Psi_0}$ contains the physical wave function $\ket{\widetilde\psi_0^{(\mathbf 0)}}$, and its auxiliary wave functions are zero. For a fixed noise realization, we denote the hierarchies immediately before and after interaction $j$ by $\ket{\widetilde\Psi_{j,\mathrm{pre}}}$ and $\ket{\widetilde\Psi_{j,\mathrm{post}}}$, respectively, and the physical wave function in $\ket{\widetilde\Psi_{j,\mathrm{pre}}}$ by $\ket{\widetilde\psi_{j,\mathrm{pre}}^{(\mathbf 0)}}$:
\begin{align}
\ket{\widetilde\Psi_{1,\mathrm{pre}}}&{}=\ket{\widetilde\Psi_0},\nonumber\\
\ket{\widetilde\Psi_{j,\mathrm{post}}}&{}=
\frac{\widetilde V_j^{(p)}\ket{\widetilde\Psi_{j,\mathrm{pre}}}}{\left\|\widetilde V_j^{(p)}\ket{\widetilde\psi_{j,\mathrm{pre}}^{(\mathbf 0)}}\right\|},
\qquad j=1,2,3.
\label{eq:dyadic-pulse-normalization}
\end{align}
All wave functions in the hierarchy are divided by the norm of the physical wave function, so the physical wave function leaves each interaction with unit norm and the auxiliary wave functions carry the bath memory across the interaction. Propagation between pulses gives
\begin{align}
\ket{\widetilde\Psi_{2,\mathrm{pre}}}&{}=\widetilde U(\tau_1,0;\mathbf z^*)
\ket{\widetilde\Psi_{1,\mathrm{post}}},\nonumber\\
\ket{\widetilde\Psi_{3,\mathrm{pre}}}&{}=\widetilde U(\tau_2,\tau_1;\mathbf z^*)
\ket{\widetilde\Psi_{2,\mathrm{post}}},\nonumber\\
\ket{\widetilde\Psi^{(p)}(t_1,t_2,t_3;\mathbf z^*)}
&{}=\widetilde U(\tau_3,\tau_2;\mathbf z^*)
\ket{\widetilde\Psi_{3,\mathrm{post}}}.
\label{eq:dyadic-pathway-trajectory}
\end{align}
Here $\widetilde U(t_{\mathrm f},t_{\mathrm i};\mathbf z^*)$ propagates the hierarchy under Eq.~\eqref{eq:dyadic-hops} from time \(t_{\mathrm i}\) to \(t_{\mathrm f}\) for a given noise realization, and $\ket{\widetilde\psi^{(p)}}$ in Eq.~\eqref{eq:dyadic-estimator} is the physical wave function in $\ket{\widetilde\Psi^{(p)}}$.

The response is obtained from the trajectory average
\begin{align}
R^{(p)}(t_1,t_2,t_3)=\Mnoise\Big\{I^{(p)}
\bra{\widetilde\psi^{(p)}}\widetilde V_S^-
\ket{\widetilde\psi^{(p)}}\Big\},
\label{eq:dyadic-estimator}
\end{align}
where the accumulated weight $I^{(p)}$ restores the squared norms removed at the three interactions,\cite{Chen2022,Gera2025}
\begin{equation}
I^{(p)}(t_1,t_2;\mathbf z^*)=
\|\widetilde\phi_0\|^2\prod_{j=1}^{3}
\left\|\widetilde V_j^{(p)}\ket{\widetilde\psi_{j,\mathrm{pre}}^{(\mathbf 0)}}\right\|^2.
\label{eq:dyadic-normalization-prefactor}
\end{equation}
Here $\|\widetilde\phi_0\|^2=2$ restores the initial dyadic normalization. The interaction norms are stored during propagation and applied only while calculating the response.

\subsection{Excitation-operator decomposition}
The collective transition dipole operator [Eq.~\eqref{eq:collective-dipole}] is a sum over pigment transition operators. Its linearity allows us to express the response of each pathway as a sum of contributions associated with excitations on smaller clusters. We decompose the transition operator over a partition $\mathcal D$ of the aggregate into nonoverlapping pigment clusters,
\begin{align}
\hat V^\pm&=\sum_{\mathbf d\in\mathcal D}\hat V_{\mathbf d}^\pm,
&\hat V_{\mathbf d}^-&=(\hat V_{\mathbf d}^+)^\dagger,\nonumber\\
\hat V_{\mathbf d}^+&=\sum_{n\in\mathbf d}(\bm\mu_n\cdot\bm\epsilon)\hat\sigma_n^\dagger.
\label{eq:eod}
\end{align}
We suppress the pulse index from here on, taking $\hat V_1^\pm=\hat V_2^\pm=\hat V_3^\pm=\hat V_S^\pm=\hat V^\pm$. Distinct polarizations can be retained by restoring the corresponding pulse index on every cluster operator. Linearity of the operator correlations gives cluster-resolved pathway sums,
\begin{subequations}
\begin{align}
R^{(\mathrm I)}&=\sum_{\mathbf b\in\mathcal D_{\mathrm B}}
\sum_{\mathbf k\in\mathcal D_{\mathrm K}}r^{(\mathrm I)}_{\{\mathbf b|\mathbf k\}},\label{eq:eod-gsb}\\
R^{(\mathrm{II})}&=\sum_{\mathbf b\in\mathcal D_{\mathrm B}}
\sum_{\mathbf k\in\mathcal D_{\mathrm K}}r^{(\mathrm{II})}_{\{\mathbf b|\mathbf k\}},\label{eq:eod-se}\\
R^{(\mathrm{III})}&=\sum_{\mathbf b\in\mathcal D_{\mathrm B}}
\sum_{\mathbf k\in\mathcal D_{\mathrm K}}
\sum_{\mathbf q\in\mathcal D_{\mathrm Q}}r^{(\mathrm{III})}_{\{\mathbf b|\mathbf k|\mathbf q\}}.
\label{eq:eod-esa}
\end{align}\end{subequations}
Here $\mathcal D_{\mathrm B}$, $\mathcal D_{\mathrm K}$, and $\mathcal D_{\mathrm Q}$ are the cluster partitions associated with the first, second, and third excitations, respectively. The labels $\mathbf b$, $\mathbf k$, and $\mathbf q$ identify the cluster on which each excitation acts, in the order they occur along the dyadic pathway. In GSB, the second pulse de-excites the first excitation, so the second excitation comes from the third pulse. Only ESA contains a third excitation and therefore requires the partition $\mathcal D_{\mathrm Q}$. For the rephasing pathways,
\begin{subequations}
\begin{align}
r^{(\mathrm I)}_{\{\mathbf b|\mathbf k\}}&=
\left\langle\hat V_{\mathbf b}^-(0)\hat V^+(\tau_1)
\hat V_S^-(\tau_3)\hat V_{\mathbf k}^+(\tau_2)\right\rangle,
\label{eq:cluster-gsb}\\
r^{(\mathrm{II})}_{\{\mathbf b|\mathbf k\}}&=
\left\langle\hat V_{\mathbf b}^-(0)\hat V^+(\tau_2)
\hat V_S^-(\tau_3)\hat V_{\mathbf k}^+(\tau_1)\right\rangle,
\label{eq:cluster-se}\\
r^{(\mathrm{III})}_{\{\mathbf b|\mathbf k|\mathbf q\}}&=
\left\langle\hat V_{\mathbf b}^-(0)\hat V_S^-(\tau_3)
\hat V_{\mathbf q}^+(\tau_2)\hat V_{\mathbf k}^+(\tau_1)\right\rangle.
\label{eq:cluster-esa}
\end{align}
\end{subequations}
Throughout, $q$ denotes the site of the ESA  excitation from the one- to the two-exciton manifold, and $\mathbf q$ denotes the corresponding cluster. In rephasing pathways, the first excitation acts on the bra and therefore appears as $\hat V_{\mathbf b}^-$ in the correlation functions; in nonrephasing pathways, it acts on the ket. The branch de-excitation and final detection operators are not decomposed. Replacing the corresponding branch operators in Eq.~\eqref{eq:dyadic-interactions} with cluster operators gives a DadHOPS representation of each cluster contribution without changing the formal response.
We evaluate the sum over first-excitation clusters by Monte Carlo sampling. For each trajectory $m$, a cluster $\mathbf b_m$ is drawn uniformly from the $N_{\mathrm B}$ clusters in $\mathcal D_{\mathrm B}$, independently of the noise realization $\mathbf z_m^*$, and the trajectory is weighted by $1/P(\mathbf b_m)=N_{\mathrm B}$,
\begin{equation}
R^{(p)}(t_1,t_2,t_3)=\frac{N_{\mathrm B}}{M}\sum_{m=1}^{M}I^{(p)}_{\mathbf b_m}
\bra{\widetilde\psi^{(p)}_{\mathbf b_m}}\widetilde V_S^-\ket{\widetilde\psi^{(p)}_{\mathbf b_m}},
\label{eq:b-estimator}
\end{equation}
where the subscript $\mathbf b_m$ denotes a trajectory of Eq.~\eqref{eq:dyadic-estimator} in which the first excitation operator is replaced by $\hat V_{\mathbf b_m}^\pm$.

Sampling the first excitation allows each trajectory to begin with an excitation localized on a single cluster. However, subsequent excitations can act on any pigment in the aggregate. For a fixed first-excitation pigment, the excitation-operator decomposition into individual pigments yields $N$ contributions to each of the GSB and SE pathways and $N^2$ contributions to the ESA pathway. In Sec.~III, we exploit the cancellation among GSB, SE, and ESA to restrict the spatial extent of subsequent excitations and reduce the computational cost of evaluating the third-order response.

\subsection{Numerical processing and convergence}

We perform the DadHOPS calculations using a development version of the MesoHOPS library.\cite{Citty2024}
The source code used for these calculations is available in the accompanying Zenodo archive.\cite{Gera2026Zenodo}

Before Fourier transformation, a one-sided cosine apodization function
\begin{equation}
w(t)=\cos\left(\frac{\pi t}{2t_{\max}}\right),
\qquad 0\le t\le t_{\max},
\label{eq:cosine-window}
\end{equation}
 is applied independently along the $t_1$ and $t_3$ axes. For the spectra in Figs.~\ref{fig:n10-uniform-total}, \ref{fig:n1000-factorized-spectra}, and~\ref{fig:n10-nr-validation}, the $t_1=0$ sample is assigned half weight in the Fourier transform, consistent with the trapezoidal rule. The signal is then zero padded to increase the displayed frequency-grid density without changing its intrinsic resolution. For the 500-pigment spectra in Fig.~\ref{fig:n1000-factorized-spectra}, the apodization function spans the first 120~fs of $t_3$, and the transform is evaluated by direct quadrature without zero padding.

We assess the convergence of the HOPS propagation, the spatial extent of the excitation window, and the Monte Carlo sampling separately. We quantify differences using the relative $L_2$ norm,\[\varepsilon=\frac{\|F-F_{\mathrm{ref}}\|_2}{\|F_{\mathrm{ref}}\|_2},\]where $F$ denotes the complex time-domain response or the real frequency-domain spectrum, as specified for each comparison, and the norm is evaluated over the stated time or frequency grid. The numerical convergence of the HOPS propagation is controlled by the hierarchy depth $\nu_{\max}$, integration step $dt$, and adaptive tolerances $\delta_a$ and $\delta_s$. We consider the propagation converged when further tightening these parameters changes the response by less than the statistical uncertainty. To assess the accuracy of the finite excitation window, we compare the response calculated with increasing window sizes, as described in Sec.~\ref{sec:finite-range} and Appendix~\ref{app:sampling}. Monte Carlo convergence is assessed by the stability of the ensemble mean with increasing trajectory count. We estimate the statistical uncertainty by bootstrap resampling of complete trajectories with replacement at the original ensemble size, unless stated otherwise. Because the GSB, SE, and ESA contributions can largely cancel, we recommend assessing numerical and statistical convergence directly on the total third-order spectrum (Appendix~\ref{app:total-validation}).

We used multiple versions of ChatGPT and
Codex (OpenAI) and Claude (Anthropic) to facilitate the
development, debugging, and testing of simulation, data
analysis, and plotting scripts. The authors reviewed the
code and results and take full responsibility for this work.

\section{Results and discussion}

Here we show how to achieve size-invariant scaling for the calculation of third-order spectra in extended molecular aggregates. By exploiting the cancellation of nonlocal contributions among GSB, SE, and ESA, we restrict the spatial extent of successive excitations such that, at fixed waiting time, the average propagation cost per trajectory reaches a plateau as the aggregate size increases. At long waiting times, an approximate factorization of the third-order response allows us to exploit the localization of individual stochastic wave functions to construct a sampling scheme that preserves the $\mathcal{O}(1)$ scaling of the total spectral calculation at fixed statistical precision.

\subsection{Nonlocal cluster contributions cancel between uncoupled clusters}
\label{sec:uncoupled-results}

\begin{figure}
\centering
\includegraphics[width=3.37in]{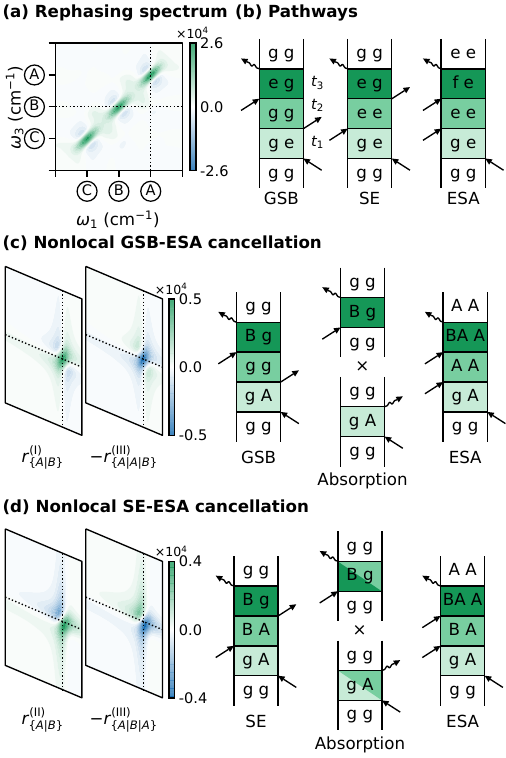}
\caption{\textbf{Exact cancellation removes the nonlocal rephasing response of an uncoupled aggregate.} (a) Rephasing 2D spectrum of an uncoupled trimer. (b) Double-sided Feynman diagrams for the GSB, SE, and ESA pathways. (c) A representative nonlocal GSB term and its ESA counterpart factorize into the same pair of first-order traces. Their contributions have equal amplitudes and opposite signs and therefore cancel. (d) The corresponding nonlocal SE and ESA terms likewise factorize into equal-amplitude contributions with opposite signs and cancel. The light, medium, and dark green shading identifies $t_1$, $t_2$, and $t_3$, respectively; two-tone cells in the first-order factors in panel (d) indicate the combined intervals $t_1+t_2$ and $t_2+t_3$. Parameters: $\epsilon_A=500~\mathrm{cm}^{-1}$, $\epsilon_B=0~\mathrm{cm}^{-1}$, $\epsilon_C=-500~\mathrm{cm}^{-1}$, $J=0$, $\lambda=20~\mathrm{cm}^{-1}$, $\gamma=10~\mathrm{cm}^{-1}$, $T=295~\mathrm K$, $t_2=10~\mathrm{fs}$, $\nu_{\max}=16$, $dt=1~\mathrm{fs}$, $t_1=0$--$290~\mathrm{fs}$ in steps of $10~\mathrm{fs}$, $t_3=1$--$300~\mathrm{fs}$, and nonadaptive propagation ($\delta_a=\delta_s=0$).}
\label{fig:uncoupled-trimer}
\end{figure}
The third-order response of an aggregate composed of independent clusters of pigments is the sum of the third-order responses of the individual clusters. Using excitation-operator decomposition, we show that nonlocal contributions (i.e., contributions in which light interacts with more than one independent cluster) either vanish or cancel exactly among GSB, SE, and ESA.\cite{Cho2005,Mukamel2000,Falvo2009} We illustrate this cancellation using an uncoupled trimer, for which the absence of cross-peaks in the rephasing spectrum is a direct consequence of the cancellation of nonlocal contributions [Fig.~\ref{fig:uncoupled-trimer}(a)].

In an uncoupled aggregate, every quantity that enters the response function factorizes over the monomers. For an uncoupled trimer with monomers $A$, $B$, and $C$, the material Hamiltonian, propagator, and initially factorized density matrix separate as
\begin{align}
\hat H_{\mathrm M}&=\hat H_{\mathrm M}^{(A)}+\hat H_{\mathrm M}^{(B)}+\hat H_{\mathrm M}^{(C)},\nonumber\\
\hat U_{\mathrm M}(t)&=\hat U_{\mathrm M}^{(A)}(t)\otimes
\hat U_{\mathrm M}^{(B)}(t)\otimes\hat U_{\mathrm M}^{(C)}(t),\nonumber\\
\hat\rho_0&=\hat\rho_0^{(A)}\otimes\hat\rho_0^{(B)}\otimes\hat\rho_0^{(C)}.
\label{eq:uncoupled-factorization}
\end{align}
The monomer Hamiltonians commute because each acts only on its own electronic states and associated bath, independently of the other monomers. Consequently, field-free evolution preserves the product form of the density operator. The transition operators for each monomer act on the corresponding monomer only; for example,
\begin{equation}
\hat V_A^\pm(t)=\hat W_A^\pm(t)\otimes\mathbb I_B\otimes\mathbb I_C,
\label{eq:cluster-tensor-operator}
\end{equation}where $\hat W_A^\pm(t)$ is the transition operator acting on monomer $A$, with the dipole projection from Eq.~\eqref{eq:eod}.

For this proof, each cluster contains one monomer, so $\mathbf b=\{b\}$, $\mathbf k=\{k\}$, and $\mathbf q=\{q\}$. The three excitation partitions ($\mathcal D_{\mathrm B}$, $\mathcal D_{\mathrm K}$, and $\mathcal D_{\mathrm Q}$) therefore coincide.  For GSB and SE, separating the terms with $b=k$ (local) from those with $b\ne k$ (nonlocal) gives
\begin{equation}
\begin{aligned} R_{\mathrm{loc}}^{(p)}&=\sum_b r_{\{\mathbf b|\mathbf b\}}^{(p)},\\
R_{\mathrm{nl}}^{(p)}&=\sum_{b\ne k}r_{\{\mathbf b|\mathbf k\}}^{(p)},\end{aligned}
\quad p=\mathrm I,\mathrm{II}.
\label{eq:local-nonlocal-sectors}
\end{equation}
For ESA, a pathway is local when all three excitation labels coincide (\(b=k=q\)) and nonlocal when the interactions involve more than one cluster. We will show explicitly how all nonlocal contributions are removed from the total response.

\subsubsection{GSB}

For a nonlocal GSB contribution with $b\ne k$ we decompose the two de-excitation operators in Eq.~\eqref{eq:cluster-gsb}, giving
\begin{equation}
r^{(\mathrm I)}_{\{\mathbf b|\mathbf k\}}=\sum_{i,j}\left\langle
\hat V_b^-(0)\hat V_i^+(\tau_1)
\hat V_j^-(\tau_3)\hat V_k^+(\tau_2)
\right\rangle.
\label{eq:gsb-expanded-clusters}
\end{equation}
Only $i=b$ and $j=k$ give a nonzero nonlocal GSB response. Because the monomers are independent and initially in their ground states, a monomer trace is nonzero only if it contains as many raising operators $\hat V^+$ as lowering operators $\hat V^-$, which we call the matched-pair condition. In Eq.~\eqref{eq:gsb-expanded-clusters}, $\hat V_b^-(0)$ creates an excitation on the bra state on monomer $b$, while $\hat V_i^+(\tau_1)$, which de-excites the bra, gives a nonzero correlation function only when $i=b$. Similarly, the ket excitation $\hat V_k^+(\tau_2)$ requires $j=k$.

The surviving nonlocal GSB term factorizes into a product of two first-order absorption correlations, one for each excited monomer. With $\zeta$ the spectator monomer, substituting
Eq.~\eqref{eq:cluster-tensor-operator} into the surviving term gives
\begin{align}
r^{(\mathrm I)}_{\{\mathbf b|\mathbf k\}}
&=\Tr_b\left[\hat W_b^-(0)\hat W_b^+(t_1)\hat\rho_0^{(b)}\right]
\nonumber\\
&\quad\times\Tr_k\left[\hat W_k^-(\tau_3)\hat W_k^+(\tau_2)\hat\rho_0^{(k)}\right]
\Tr_\zeta\hat\rho_0^{(\zeta)}
\label{eq:gsb-spectator-trace}
\end{align}
where the spectator trace is one ($\Tr_\zeta\hat\rho_0^{(\zeta)}=1$). Because the unexcited monomer $k$ is stationary under its material Hamiltonian, the cyclic property of the trace allows a common time shift in the $k$ factor,
\begin{align}
&\Tr_k\left[\hat W_k^-(\tau_3)\hat W_k^+(\tau_2)\hat\rho_0^{(k)}\right]
\nonumber\\
&\qquad=\Tr_k\left[\hat W_k^-(t_3)\hat W_k^+(0)\hat\rho_0^{(k)}\right].
\label{eq:stationary-time-shift}
\end{align}
Hence the nonlocal GSB contribution is exactly
\begin{align}
r^{(\mathrm I)}_{\{\mathbf b|\mathbf k\}}
&=\Tr_b\left[\hat W_b^-(0)\hat W_b^+(t_1)\hat\rho_0^{(b)}\right]
\nonumber\\
&\quad\times\Tr_k\left[\hat W_k^-(t_3)\hat W_k^+(0)\hat\rho_0^{(k)}\right].
\label{eq:factorized-gsb}
\end{align}
Defining the first-order absorption correlation
\begin{equation}
A_x(t)=\Tr_x\left[\hat W_x^-(t)\hat W_x^+(0)\hat\rho_0^{(x)}\right],
\label{eq:cluster-linear-correlation}
\end{equation}
the nonlocal GSB response is $r^{(\mathrm I)}_{\{\mathbf b|\mathbf k\}}=A_b^*(t_1)A_k(t_3)$. The complex conjugate arises because the bra-side factor contains the optical operators in the reverse order from the absorption correlation.
The two first-order responses describe independent monomers. Because monomer \(k\) remains in equilibrium until its excitation, its response depends only on the interval \(t_3\), making the product independent of \(t_2\). Thus the factorization retains the bath dynamics within each first-order correlation and does not require the bath memory on $b$ to decay during the waiting interval.

\subsubsection{SE}

Applying the matched-pair condition to Eq.~\eqref{eq:cluster-se} shows that the third interaction must de-excite the bra on monomer \(b\) and the subsequent detection operator must act on monomer \(k\) to give a nonzero contribution,
\begin{align}
r^{(\mathrm{II})}_{\{\mathbf b|\mathbf k\}}
&=\Tr_b\left[\hat W_b^-(0)\hat W_b^+(t_1+t_2)\hat\rho_0^{(b)}\right]
\nonumber\\
&\quad\times\Tr_k\left[\hat W_k^-(t_2+t_3)\hat W_k^+(0)\hat\rho_0^{(k)}\right].
\label{eq:factorized-se}
\end{align}
Nonlocal SE retains an optical coherence across the waiting interval, rather than a population on a single monomer. Its factorized response is $r^{(\mathrm{II})}_{\{\mathbf b|\mathbf k\}}=A_b^*(t_1+t_2)A_k(t_2+t_3)$: the bra and ket excitations reside on different monomers, so both optical correlations extend through $t_2$. For the dissipative baths considered here, these correlations decay through dephasing, and the nonlocal SE contribution tends to zero at long waiting times. \par Dephasing and pathway cancellation are distinct mechanisms. Dephasing reduces the magnitude of the individual SE term, whereas cancellation removes it from the total response through an equal ESA contribution with the opposite sign, even at short waiting times when the coherence remains finite.

\subsubsection{ESA}

Expanding the detection operator in Eq.~\eqref{eq:cluster-esa} gives
\begin{equation}
r^{(\mathrm{III})}_{\{\mathbf b|\mathbf k|\mathbf q\}}=\sum_j\left\langle
\hat V_b^-(0)\hat V_j^-(\tau_3)
\hat V_q^+(\tau_2)\hat V_k^+(\tau_1)
\right\rangle.
\label{eq:esa-expanded-clusters}
\end{equation}
The raising operators in Eq.~\eqref{eq:esa-expanded-clusters} act on monomers $k$ and $q$, and the lowering operators act on $b$ and $j$. The matched-pair condition requires each monomer to carry as many raising as lowering operators, so $\{b,j\}=\{k,q\}$ and
\begin{equation}
r^{(\mathrm{III})}_{\{\mathbf b|\mathbf k|\mathbf q\}}=0
\quad\text{if }b\notin\{k,q\}.
\label{eq:esa-zero-patterns}
\end{equation}
The nonzero nonlocal ESA terms are those with $b=k\ne q$ ($j=q$) and $b=q\ne k$ ($j=k$). Commuting operators on different monomers, taking their separate traces, and shifting the time origins yields
\begin{align}
r^{(\mathrm{III})}_{\{\mathbf b|\mathbf b|\mathbf q\}}
&=\Tr_b\left[\hat W_b^-(0)\hat W_b^+(t_1)\hat\rho_0^{(b)}\right]
\nonumber\\
&\quad\times\Tr_q\left[\hat W_q^-(t_3)\hat W_q^+(0)\hat\rho_0^{(q)}\right],
\label{eq:factorized-esa-gsb}\\
r^{(\mathrm{III})}_{\{\mathbf b|\mathbf k|\mathbf b\}}
&=\Tr_b\left[\hat W_b^-(0)\hat W_b^+(t_1+t_2)\hat\rho_0^{(b)}\right]
\nonumber\\
&\quad\times\Tr_k\left[\hat W_k^-(t_2+t_3)\hat W_k^+(0)\hat\rho_0^{(k)}\right].
\label{eq:factorized-esa-se}
\end{align}
The first product equals the GSB term with labels $(b,q)$; the second equals the SE term with labels $(b,k)$. In the cluster-resolved notation,
\begin{equation}
\begin{aligned} r^{(\mathrm I)}_{\{\mathbf b|\mathbf q\}}-r^{(\mathrm{III})}_{\{\mathbf b|\mathbf b|\mathbf q\}}&=0\quad(b\ne q),\\
\qquad
r^{(\mathrm{II})}_{\{\mathbf b|\mathbf k\}}-r^{(\mathrm{III})}_{\{\mathbf b|\mathbf k|\mathbf b\}}&=0\quad(b\ne k),\end{aligned}\label{eq:pairwise-pathway-cancellation}
\end{equation}
and the total rephasing response therefore reduces to
\begin{equation}
\begin{aligned} S^{(\mathrm{rp})}&=\sum_b\bigl[
r^{(\mathrm I)}_{\{\mathbf b|\mathbf b\}}+r^{(\mathrm{II})}_{\{\mathbf b|\mathbf b\}}-r^{(\mathrm{III})}_{\{\mathbf b|\mathbf b|\mathbf b\}}\bigr].\end{aligned}
\label{eq:uncoupled-local-response}
\end{equation}
For a single two-level pigment, the local ESA term vanishes in the hard-core limit because that pigment cannot carry two excitations. A cluster containing several coupled pigments can instead support local ESA through simultaneous excitation of different pigments. When such clusters remain dynamically independent, these local ESA contributions are retained in Eq.~\eqref{eq:uncoupled-local-response}.

The proof extends directly to any number of independent clusters: all additional spectator traces equal one. It allows arbitrary intracluster electronic coupling and local bath memory provided the clusters do not couple in any excitation manifold, share no bath, and start in a factorized stationary state. Exact cancellation consequently requires neither weak system--bath coupling nor a Markov approximation.

Excitation-operator decomposition identifies the cancelling cluster contributions explicitly. The nonlocal GSB term with $b\ne k$ and the ESA term with $b=k\ne q$ yield identical first-order products [Eqs.~\eqref{eq:factorized-gsb} and \eqref{eq:factorized-esa-gsb}]; the nonlocal SE term and the ESA term with $b=q\ne k$ form a second cancelling pair. Each pair enters the total response with opposite signs. The nonrephasing response cancels in the same way: its nonlocal GSB and SE terms factorize into $A_b(t_1)A_k(t_3)$ and $A_b(t_1+t_2+t_3)A_k^*(t_2)$, and the nonrephasing ESA terms with $k=b\ne q$ and with $k=q\ne b$ reproduce these products with the opposite sign.
Consequently, for a given first-excitation pigment, we need only consider subsequent excitations within the same independent cluster to calculate the total third-order response. Fig.~\ref{fig:uncoupled-trimer}(a) illustrates this cancellation for three pigments with different transition energies, while panels (c) and (d) show the two canceling pairs.

\subsection{Constructing 2D spectra from finite excitation windows}
\label{sec:finite-range}
 \begin{figure*}[!t] \centering \includegraphics[width=6.9in]{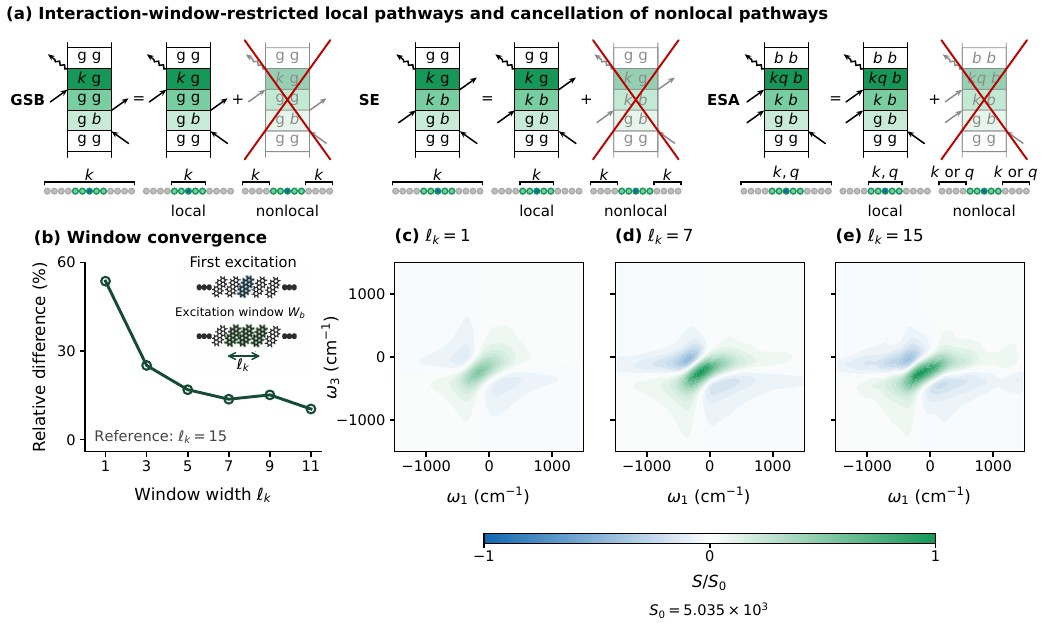} \caption{\textbf{Total-spectrum comparisons test finite interaction windows.} (a) Top row: each pathway's sum over later-excitation sites splits into local terms, with every later excitation inside the window $W_b$ around the first-excitation site $b$, and nonlocal terms with a later excitation outside it; the nonlocal terms cancel in the total response and are dropped. Chains below the diagrams mark $b$ (blue), the window (green), and the sites each term sums over (brackets). (b) Relative $L_2$ difference of the real rephasing total spectrum in a 51-site chain for first excitation on site 26 as a function of the common excitation window width $\ell_k$, relative to the width-15 reference. The inset shows the central first-excitation site ($b=26$) and the excitation window. (c--e) Total spectra for $\ell_k=1$, $7$, and $15$, respectively, on a shared color scale $S/S_0$, where $S_0$ is the maximum absolute amplitude of the width-15 spectrum within the displayed frequency range. Parameters: 51 pigments, $E_n=0$, $J_{n,n+1}=-50~\mathrm{cm}^{-1}$, $\lambda=100~\mathrm{cm}^{-1}$, $\gamma=50~\mathrm{cm}^{-1}$, $T=295~\mathrm K$, $t_2=100~\mathrm{fs}$, $t_1=3$--$147~\mathrm{fs}$ in steps of $3~\mathrm{fs}$, $t_3=0.5$--$150~\mathrm{fs}$, $dt=0.5~\mathrm{fs}$, $\nu_{\max}=20$, $\delta_a=10^{-4}$, $\delta_s=10^{-5}$, and $10^4$ trajectories per pathway.} \label{fig:chain51-locality} \end{figure*}

In coupled aggregates, we can calculate the total third-order response by restricting subsequent excitations to a finite window $W_b$ around the first-excitation pigment $b$. The excitation initially localized on pigment $b$ spreads over a finite region of the aggregate during the response.\cite{Falvo2009} When a subsequent excitation occurs sufficiently far outside this region, the corresponding contributions factorize and cancel in the total response, analogous to the cancellation between independent clusters demonstrated in Sec.~\ref{sec:uncoupled-results} [Fig.~\ref{fig:chain51-locality}(a)]. We therefore restrict the excitation operators associated with subsequent excitations to pigments within $W_b$. We retain the full system--bath Hamiltonian during propagation, and the de-excitation and detection operators act on all pigments.

The spatial extent of the excitation window depends on both the optical coherence length during $t_1$ and $t_3$ and the distance over which energy transfer occurs during $t_2$. We therefore treat the size of the excitation window as a convergence parameter. For a linear chain, we define $W_b$ to contain $\ell_k$ pigments centered on the first-excitation pigment $b$. Since the finite excitation window approximation relies on cancellation among GSB, SE, and ESA, we assess convergence with increasing $\ell_k$ using the total third-order response.

A relatively small excitation window captures the principal features of the two-dimensional spectrum of a 51-pigment chain [Fig.~\ref{fig:chain51-locality}(b--e)]. For a first excitation on the central pigment ($b=26$) and a waiting time of $t_2=100$~fs, we compare the real part of the total rephasing spectrum calculated using increasing excitation window sizes to a reference calculation with $\ell_k=15$. Increasing the excitation window from a single pigment to seven pigments reduces the relative $L_2$ difference from 54\% to 14\%.

\subsection{Finite excitation windows enable size-invariant propagation cost}
\label{sec:size-scaling}

\begin{figure}
\centering
\includegraphics[width=3.37in]{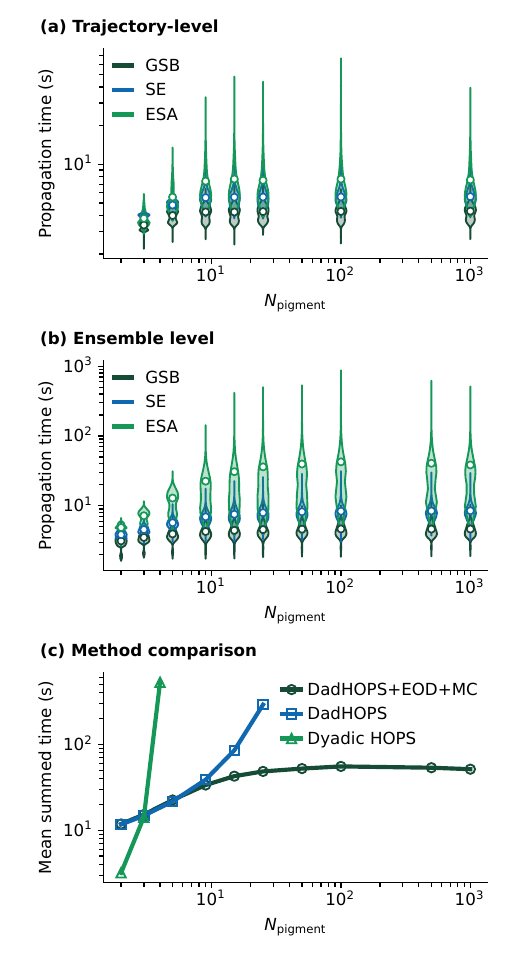}
\caption{\textbf{Local propagation and stochastic excitation sampling yield a plateau in the average propagation time per trajectory as the aggregate size increases.} (a) Distributions of recorded propagation times for locally initialized GSB, SE, and ESA trajectories at $t_1=147~\mathrm{fs}$. (b) Pathway propagation-time distributions for the DadHOPS+EOD+MC calculation, pooled over the $t_1$ scan. White circles denote means in (a,b). (c) Mean summed GSB+SE+ESA propagation time per seed/$t_1$ record for DadHOPS+EOD+MC (dark-green circles), DadHOPS (blue squares), and nonadaptive dyadic HOPS (green triangles). The DadHOPS+EOD+MC timings fix $b=1$ in (a) and sample $b$ uniformly in (b); they restrict the GSB second excitation to $b$ and the SE and ESA later excitations to $b\pm3$, clipped at the chain ends. Times include propagation only, not model construction. Settings: $(J,\lambda,\gamma)=(-50,100,50)~\mathrm{cm}^{-1}$, $T=295~\mathrm{K}$, zero disorder, $(t_2,t_3,dt)=(100,150,0.5)~\mathrm{fs}$, $\nu_{\max}=20$, and adaptive $\delta_a=\delta_s=5\times10^{-4}$ (zero for dyadic HOPS). Panels (b,c) use $t_1=3,6,\ldots,147~\mathrm{fs}$.}
\label{fig:size-invariance}
\end{figure}

Combining excitation-operator decomposition, DadHOPS propagation, and Monte Carlo sampling makes the propagation cost per trajectory independent of aggregate size (Fig.~\ref{fig:size-invariance}). Each trajectory restricts its later excitations to a fixed set of sites around the first excitation $b$, so the width of this window, not the length of the chain, sets the size of the adaptive basis. With the first excitation fixed at the chain end ($b=1$), the propagation time of each pathway stops growing once the chain is longer than the excitation window [Fig.~\ref{fig:size-invariance}(a)]. The computational cost to calculate an ensemble by sampling $b$ uniformly and scanning $t_1$ shows the same plateau for every pathway [Fig.~\ref{fig:size-invariance}(b)]. ESA is the most expensive pathway because it reaches the two-exciton manifold, and at $N=1000$ the full dyadic embedding contains more than $10^6$ states, yet its propagation time also plateaus.

Here, size-invariant scaling computational cost for third-order response functions arises from the combination of adaptive propagation, spatially localized excitation operators, and Monte Carlo sampling. In Fig. 3(c), we compare the average propagation time summed over the GSB, SE, and ESA pathways for three different methods. While DadHOPS (blue squares) substantially reduces the computational cost relative to nonadaptive dyadic HOPS (green triangles), the computational cost continues to increase with aggregate size. Combining DadHOPS with excitation-operator decomposition and Monte Carlo sampling (dark green circles), the average propagation time reaches a plateau of approximately 54 s for aggregates containing 50 to 1000 pigments.

The computational cost of the finite excitation window approach depends on the waiting time ($t_2$). As energy transfer occurs during $t_2$, the excitation can move increasingly far from the first-excitation pigment $b$. Consequently, the excitation window required to converge the third-order response, in particular the ESA contribution, must encompass an increasingly large number of pigments. In Sec.~\ref{sec:n10-factorization}, we exploit the decay of correlations at long waiting time between the initial optical coherence and the subsequent system–bath dynamics to remove this dependence of the excitation window on the distance over which energy transfer occurs.

\subsection{Projected doorway--window approximation at long waiting times}
\label{sec:n10-factorization}

At sufficiently long waiting times, we can approximate each local contribution to the third-order response as a product of lower-order response functions by exploiting the decay of correlations between the initial optical coherence and the subsequent system--bath dynamics. For GSB, spectral diffusion during $t_2$ leads to the decay of correlations between the optical coherence intervals $t_1$ and $t_3$,\cite{Kwak2007,Sanda2015} allowing us to factorize the third-order response into a product of two linear response functions.\cite{YanMukamel1991,YangFleming1999} For SE and ESA, the system occupies the one-exciton manifold during $t_2$, and the factorization additionally depends on the decay of correlations between the initial optical coherence and the excited-state dynamics.\cite{YanMukamel1990,ZhangMeierChernyakMukamel1998} We develop a common description of these factorizations using the doorway--window representation of the third-order response.\cite{YanMukamel1990,Mukamel1995,TanimuraMukamel1993,ZhangMeierChernyakMukamel1998,Abramavicius2009}

In the doorway--window representation, the first two light--matter interactions and the evolution during $t_1$ prepare a doorway operator that evolves during the waiting time $t_2$. The window operator describes the third light--matter interaction, the evolution during $t_3$, and detection. Defining the time evolution of a system--bath operator $X$ as
\begin{equation*}
 \mathcal U(t)X=\ee^{-\ii\hat H_{\mathrm M}t/\hbar}X\ee^{\ii\hat H_{\mathrm M}t/\hbar},
\end{equation*}
we can express the rephasing response functions of Eqs.~\eqref{eq:cluster-gsb}--\eqref{eq:cluster-esa} for a first excitation on pigment $b$ in the doorway--window representation. For SE and ESA, we sum over all second-excitation sites using the single-cluster partition $\mathcal D_{\mathrm K}=\{\mathbf S\}$, where $\mathbf S=\{1,\ldots,N\}$. We obtain
\begin{align}
 r^{(\mathrm I)}_{\{\mathbf b|\mathbf k\}}&=\Tr\big\{\hat V_S^-\,\mathcal U(t_3)\big[\hat V_k^+\,\mathcal U(t_2)[D^{g}_b(t_1)]\big]\big\},\nonumber\\
 r^{(\mathrm{II})}_{\{\mathbf b|\mathbf S\}}&=\Tr\big\{\hat V_S^-\,\mathcal U(t_3)\big[\mathcal U(t_2)[D_b(t_1)]\,\hat V^+\big]\big\},\nonumber\\
 r^{(\mathrm{III})}_{\{\mathbf b|\mathbf S|\mathbf q\}}&=\Tr\big\{\hat V_S^-\,\mathcal U(t_3)\big[\hat V_q^+\,\mathcal U(t_2)[D_b(t_1)]\big]\big\},
 \label{eq:doorway-window-pathways}
\end{align}
with the doorways
\begin{equation}
 D_b(t_1)=\hat V^+\,\mathcal U(t_1)\big[\hat\rho_0\hat V_b^-\big],\quad
 D^{g}_b(t_1)=\mathcal U(t_1)\big[\hat\rho_0\hat V_b^-\big]\,\hat V^+.
 \label{eq:doorways}
\end{equation}
Since both doorway operators retain the full system--bath dynamics during $t_1$, the doorway--window representation in Eq.~\eqref{eq:doorway-window-pathways} is exact. The approximation enters when we project the doorway operators in Sec.~\ref{sec:n10-factorization-results}.

For all three rephasing pathways, the trace of the doorway operator is the complex conjugate of the first-order absorption correlation function for excitation on pigment $b$. The second light--matter interaction returns the system to the electronic ground state for GSB and prepares a state in the one-exciton manifold for SE and ESA. Using the cyclic property of the trace in Eq.~\eqref{eq:doorways}, we find
\begin{equation}
 \Tr D_b(t_1)=\Tr D^{g}_b(t_1)=\big\langle\hat V_b^-(0)\,\hat V^+(t_1)\big\rangle\equiv A_b^*(t_1),
 \label{eq:doorway-trace}
\end{equation}
where
\begin{equation}
    A_b(t)=\langle\hat V^-(t)\hat V_b^+(0)\rangle
    \label{eq:local-absorption-correlation}
\end{equation}
is the first-order absorption correlation function for excitation on pigment $b$ followed by collective de-excitation. Thus, for SE and ESA, we can incorporate the sum over all second-excitation sites into a single linear response function. For the nonrephasing pathways, the corresponding doorway operators are $D_b^\dagger(t_1)$ and $D_b^{g\dagger}(t_1)$, with traces $A_b(t_1)$.

\subsubsection{Projected doorways and lower-order factorization}
\label{sec:n10-factorization-results}

We can separate the initial optical coherence from the subsequent system--bath dynamics by approximating each doorway operator as the product of its trace and a normalized reference state $D^{(0)}$ that is independent of $t_1$. Defining the projection operators $\mathcal P X=D^{(0)}\Tr X$ and $\mathcal Q=1-\mathcal P$, we can express the doorway operator as
\begin{equation}
 D_b(t_1)=A_b^*(t_1)\,D^{(0)}+\mathcal Q D_b(t_1).
 \label{eq:projected-doorway}
\end{equation}

The projected doorway approximation neglects the contribution of the traceless remainder $\mathcal Q D_b(t_1)$ to the third-order response. We choose the reference state separately for GSB and for SE and ESA.

\begin{figure}
\centering
\includegraphics[width=3.37in]{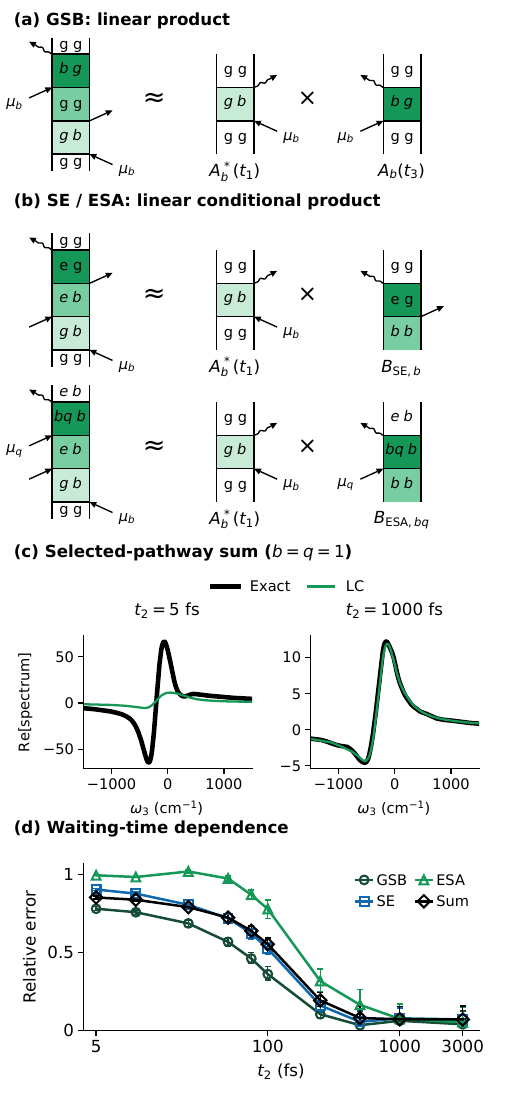}
\caption{\textbf{Local pathways factorize at longer waiting times.} (a) Local GSB and its linear product (LP). (b) SE/ESA linear conditional (LC) products with $b=q=1$ and all $k$. (c) Real spectra of the selected-pathway sum at $t_2=5$ and $1000~\mathrm{fs}$: third-order reference (black) and LP GSB plus LC SE/ESA (green). (d) Complex-time relative errors, Eq.~\eqref{eq:factorization-error}, for each pathway and their signed sum. Bars show the 2.5th--97.5th percentiles of 500 independent-bootstrap replicates. Parameters: $N=10$, $J=-50~\mathrm{cm}^{-1}$, $\lambda=100~\mathrm{cm}^{-1}$, $\gamma=50~\mathrm{cm}^{-1}$, $T=295~\mathrm K$, $t_1=48~\mathrm{fs}$, $t_3=300~\mathrm{fs}$, $\nu_{\max}=20$, $\delta_a=10^{-4}$, $\delta_s=10^{-5}$, and $dt=0.5~\mathrm{fs}$.}
\label{fig:n10-factorization}
\end{figure}

The third-order GSB response approaches a product of two first-order response functions when the waiting time is long compared to the timescale of bath relaxation [Fig.~\ref{fig:n10-factorization}(a)]. Since the GSB doorway lies in the electronic ground state, the remainder $\mathcal Q D_b^g(t_1)$ arises entirely from the displacement of the bath during $t_1$. Choosing the equilibrium ground state ($D^{(0)}=\hat\rho_0$) as the reference state and noting that $\hat\rho_0$ is stationary, we obtain the linear product (LP) approximation
\begin{equation}
 r_{\{\mathbf b|\mathbf k\}}^{(\mathrm I),\mathrm{LP}}(t_1,t_2,t_3)
 =A_b^*(t_1)A_k(t_3)
 \label{eq:gsb-linear-product}
\end{equation}
where the GSB response does not depend on $t_2$ for sufficiently long waiting times.

For SE and ESA, we retain the excited-state system--bath dynamics during the waiting time by choosing a reference state with the excitation localized on pigment $b$ and the bath in its ground-state equilibrium [Fig.~\ref{fig:n10-factorization}(b)]. Substituting $D_b^{(0)}=\ketbra{b}{b}\otimes\hat\rho_{\mathrm B}$ for the doorway operator in Eq.~\eqref{eq:doorway-window-pathways}, we obtain the conditional response functions
\begin{align}
 B_{\mathrm{SE},b}(t_2,t_3)&=\Tr\big\{\hat V_S^-\,\mathcal U(t_3)\big[\mathcal U(t_2)[D_b^{(0)}]\,\hat V^+\big]\big\},\nonumber\\
 B_{\mathrm{ESA},bq}(t_2,t_3)&=\Tr\big\{\hat V_S^-\,\mathcal U(t_3)\big[\hat V_q^+\,\mathcal U(t_2)[D_b^{(0)}]\big]\big\}.
 \label{eq:conditional-responses}
\end{align}
Combining Eqs.~\eqref{eq:projected-doorway} and \eqref{eq:conditional-responses}, we obtain the linear conditional (LC) product approximation for SE and ESA,
\begin{align}
 r_{\{\mathbf b|\mathbf S\}}^{(\mathrm{II}),\mathrm{LC}}
 &=A_b^*(t_1)B_{\mathrm{SE},b}(t_2,t_3),\nonumber\\
 r_{\{\mathbf b|\mathbf S|\mathbf q\}}^{(\mathrm{III}),\mathrm{LC}}
 &=A_b^*(t_1)B_{\mathrm{ESA},bq}(t_2,t_3),
 \label{eq:fixed-bra-linear-conditional}
\end{align}
where $\mathbf S=\{1,\ldots,N\}$ includes all second-excitation sites.

The LC approximation removes the need to window the second excitation operator in the SE and ESA pathways because we can evaluate the sum over all second-excitation sites using the collective de-excitation operator in the first-order absorption correlation function [Eqs.~\eqref{eq:doorway-trace} and \eqref{eq:local-absorption-correlation}]. Consequently, we can initialize both the linear and conditional response calculations on a single pigment ($b$). While we neglect them here, we note that LC factorization can be used for other models which could include biexciton shifts, different $e \rightarrow f$ transition moments, or double occupancy on the same site.

The accuracy of the LC approximation depends on the contribution of the doorway remainder to the third-order response after propagation during the waiting time. For SE, substituting Eq.~\eqref{eq:projected-doorway} into Eq.~\eqref{eq:doorway-window-pathways}, we find
\begin{equation}
\begin{split}
 \delta r^{(\mathrm{II})}_{\{\mathbf b|\mathbf S\}}
 &=r^{(\mathrm{II})}_{\{\mathbf b|\mathbf S\}}-r^{(\mathrm{II}),\mathrm{LC}}_{\{\mathbf b|\mathbf S\}}\\
 &=\Tr\big\{\hat V_S^-\,\mathcal U(t_3)\big[\mathcal U(t_2)[\mathcal Q D_b(t_1)]\,\hat V^+\big]\big\},
\end{split}
 \label{eq:projection-error}
\end{equation}
with an analogous expression for ESA. Thus, even when the remainder is large at the end of the initial coherence interval, the LC approximation can become accurate as the contribution of the remainder to the response decays during $t_2$. To understand the physical processes associated with this decay, we separate the remainder into an electronic and a bath contribution,
\begin{equation}
 \mathcal Q D_b=\big[\Tr_{\mathrm B}D_b-A_b^*\ketbra{b}{b}\big]\otimes\hat\rho_{\mathrm B}
 +\big[D_b-(\Tr_{\mathrm B}D_b)\otimes\hat\rho_{\mathrm B}\big].
 \label{eq:doorway-remainder}
\end{equation}
Electronic dephasing, energy transfer, and bath relaxation can all contribute to the decay of the factorization error in the projected doorway approximation. The first term in Eq.~\eqref{eq:doorway-remainder} describes the electronic coherences and changes in the spatial distribution of the excitation that arise during $t_1$, with the bath in its ground-state equilibrium. The interaction with the local vibrational environments leads to dephasing of the electronic coherences. Since we assign the full trace of the doorway operator to pigment $b$ in the reference state, each diagonal contribution on a pigment $j\ne b$ is accompanied by an equal and opposite contribution on pigment $b$. Energy transfer during $t_2$ reduces the difference between the population distributions arising from excitations initially localized on these two pigments. The second term in Eq.~\eqref{eq:doorway-remainder} describes the system--bath correlations and bath displacement generated during $t_1$, whose influence on the subsequent optical response decreases as the bath relaxes.

The LP and LC approximations reproduce the selected contributions to the third-order response of a ten-pigment chain at sufficiently long waiting times [Fig.~\ref{fig:n10-factorization}(c,d)]. For a first excitation on pigment $b=1$ and an initial coherence time of $t_1=48~\mathrm{fs}$, we calculate the GSB response with $k=1$ and the SE and ESA responses with $\mathcal D_{\mathrm K}=\{\mathbf S\}$ and $q=1$ for ESA. We quantify the relative error of each factorized response using
\begin{equation}
 \varepsilon_p(t_2)=
 \frac{\|r_{\mathrm{sel}}^{(p)}-r_{\mathrm{sel}}^{(p),\mathrm{fact}}\|_{2,t_3}}
 {\|r_{\mathrm{sel}}^{(p)}\|_{2,t_3}},
 \label{eq:factorization-error}
\end{equation}
where $p=\mathrm I,\mathrm{II},\mathrm{III}$ denotes GSB, SE, and ESA, respectively. At $t_2=5$~fs, the factorized response (green line) substantially underestimates the amplitude of the third-order response (black line), whereas at $t_2=1000$~fs the two spectra are in good agreement without rescaling [Fig.~\ref{fig:n10-factorization}(c)]. The relative errors decrease with increasing waiting time up to approximately 500~fs for GSB and SE and 1000~fs for ESA [Fig.~\ref{fig:n10-factorization}(d)]. At longer waiting times, the relative errors are approximately 3--8\%.

The waiting-time dependence of the factorization error is consistent with the relaxation of the bath and the decay of electronic coherences during $t_2$ (Appendix~\ref{app:linear-product}). For GSB, the auxiliary-state weight $W_{\mathrm{aux}}^{(b)}$ associated with pigment $b$ decreases alongside the relative error of the LP approximation [Fig.~\ref{fig:waiting-time-factorization}(a,b)]. For SE, including additional electronic coherences in the initial state of the conditional response ($\sum_{k=1}^{4}\ketbra{k}{1}$) substantially reduces the relative error at short waiting times ($t_2\lesssim50~\mathrm{fs}$). By $t_2=250$~fs, however, the two initial conditions produce nearly identical errors [Fig.~\ref{fig:waiting-time-factorization}(c)]. For ESA, retaining the excited-state dynamics during the waiting time reduces the relative error at $t_2=1000$~fs from 42\% for the LP approximation to 7\% for the LC approximation [Fig.~\ref{fig:waiting-time-factorization}(d)].

\subsubsection{Monte Carlo sampling of the ESA excitation site $q$}
\label{sec:uniform-total}

At long waiting times, we can remove the need for a finite excitation window by combining the projected doorway approximation with Monte Carlo sampling of the third excitation in ESA. Combining the LP approximation for GSB [Eq.~\eqref{eq:gsb-linear-product}] with the LC approximations for SE and ESA [Eq.~\eqref{eq:fixed-bra-linear-conditional}], we obtain the total rephasing response
\begin{align}
 S_{\mathrm{LC}}^{(\mathrm{rp})}
 &=\left[\sum_b A_b(t_1)\right]^*
   \left[\sum_k A_k(t_3)\right]\nonumber\\
 &\quad+\sum_b A_b^*(t_1)
 \left[B_{\mathrm{SE},b}(t_2,t_3)-B_{\mathrm{ESA},b}(t_2,t_3)\right],
 \label{eq:lc-total}
\end{align}
where $B_{\mathrm{ESA},b}=\sum_q B_{\mathrm{ESA},bq}$. The sums over $b$ and $k$ in the GSB contribution can be evaluated independently using first-order absorption calculations. For the conditional ESA response, however, the third excitation can occur on any of the $N$ pigments in the aggregate.

\begin{figure}[H]
\centering
\includegraphics[width=3.37in]{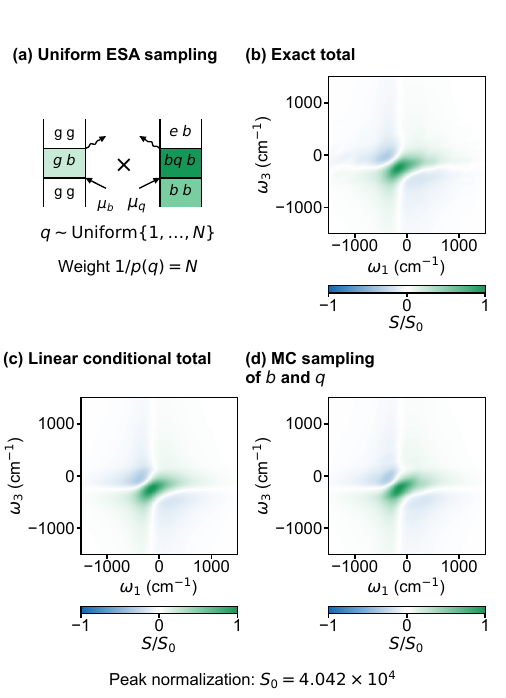}
\caption{\textbf{Uniform Monte Carlo sampling reproduces the principal features of the total rephasing spectrum of a ten-pigment chain.} (a) Product-form double-sided Feynman diagrams for conjugate absorption times conditional ESA. Rephasing 2D totals for $N=10$, $t_2=1000~\mathrm{fs}$: (b) exact all-site reference; (c) LC reconstruction with explicitly summed $b$ and uniformly sampled $q$; (d) LC reconstruction sampling both $b$ and $q$. Model parameters follow Fig.~\ref{fig:n10-factorization}.}
\label{fig:n10-uniform-total}
\end{figure}

We evaluate the sum over third-excitation sites ($q$) using Monte Carlo sampling [Fig.~\ref{fig:n10-uniform-total}(a)]. For a fixed first-excitation pigment ($b$), we select a single pigment ($q_m$) uniformly from the aggregate for each trajectory ($m$), independently of the bath noise ($\mathbf z_m^*$). Weighting each trajectory by the inverse probability of selecting pigment $q_m$, we obtain
\begin{equation}
 \begin{aligned}
B_{\mathrm{ESA},b}
 &\;\text{$=$}\frac{N}{M}\sum_{m=1}^{M}
 \mathfrak B_{\mathrm{ESA},bq_m}(\mathbf z_m^*),\\
 q_m&\sim\mathrm{Uniform}\{1,\ldots,N\}.
 \end{aligned}
 \label{eq:uniform-conditional-esa}
\end{equation}
where $\mathfrak B_{\mathrm{ESA},bq_m}$ is the conditional ESA response of an individual trajectory. Thus, we can obtain an unbiased estimate of the sum over all third-excitation sites while applying the third excitation operator to a single pigment in each trajectory. We can similarly sample the first-excitation pigment ($b$) using the procedure introduced in Sec.~II~E.

Uniform Monte Carlo sampling of the excitation operators reproduces the principal features of the total rephasing spectrum of a ten-pigment chain at $t_2=1000~\mathrm{fs}$ [Fig.~\ref{fig:n10-uniform-total}(b--d)]. We compare the real part of the reconstructed two-dimensional spectrum with the full third-order response [Fig.~\ref{fig:n10-uniform-total}(b)] over the frequency range $[-1500,1500]~\mathrm{cm}^{-1}$ along both frequency axes. Summing explicitly over the first-excitation pigment ($b$) and sampling the third-excitation pigment ($q$) results in a relative $L_2$ difference of $10.60\%$ [Fig.~\ref{fig:n10-uniform-total}(c)]. Sampling both $b$ and $q$ results in a relative $L_2$ difference of $11.89\%$ [Fig.~\ref{fig:n10-uniform-total}(d)]. We demonstrate the corresponding reconstruction of the nonrephasing spectrum in Appendix~\ref{app:nonrephasing}.

While uniform Monte Carlo sampling removes the explicit sum over third-excitation sites, the number of trajectories required to achieve a fixed statistical precision can increase with aggregate size. To address this limitation, we exploit the cancellation between GSB and ESA at the level of individual stochastic trajectories.

\subsubsection{Matched-noise sampling of GSB and ESA}
\label{sec:matched-noise-gsb-esa}

The LC approximation allows us to exploit the cancellation between GSB and ESA at the level of individual stochastic trajectories. Although the ensemble-averaged excitation can spread over a large number of pigments during the waiting time, individual stochastic wave functions remain localized. When the third excitation occurs sufficiently far from the excitation present at the end of the waiting time, the conditional ESA response approaches the first-order absorption response of the third-excitation pigment, analogous to the cancellation between independent clusters demonstrated in Sec.~\ref{sec:uncoupled-results}.

To make this cancellation explicit, we rewrite Eq.~\eqref{eq:lc-total} in terms of the difference between the GSB and ESA contributions associated with each third-excitation pigment ($q$),
\begin{equation}
\begin{aligned}
S_{\mathrm{LC}}^{(\mathrm{rp})}
&= \sum_b A_b^*(t_1)
   \Bigl[B_{\mathrm{SE},b}(t_2,t_3) \\
&\quad + \sum_q \left(
   A_q(t_3)-B_{\mathrm{ESA},bq}(t_2,t_3)
   \right)\Bigr].
\end{aligned}
\end{equation}
We exploit the cancellation between GSB and ESA contributions by directly sampling their difference using the same realization of the bath noise during the detection time. For each first-excitation pigment ($b$), we uniformly sample $M_b$ third-excitation pigments ($q_{bm}$) to obtain the Monte Carlo estimate of the total rephasing response,
\begin{equation}\begin{aligned}
S_{\mathrm{LC}}^{(\mathrm{rp})}
&=\sum_b A_b^*(t_1)\Bigl[B_{\mathrm{SE},b}(t_2,t_3)\\
&\quad+\frac{N}{M_b}\sum_{m=1}^{M_b}\Bigl(\mathfrak A_{q_{bm}}(t_3;\widetilde{\mathbf z}_m^*)
-\mathfrak B_{\mathrm{ESA},bq_{bm}}(t_2,t_3;\mathbf z_m^*)\Bigr)\Bigr].
\end{aligned}
\label{eq:n500-paired-reconstruction}
\end{equation}
Here, $\mathfrak A_q$ and $\mathfrak B_{\mathrm{ESA},bq}$ are the first-order absorption and conditional ESA responses of an individual stochastic trajectory, respectively. Given the realization of the bath noise ($\mathbf z_m^*$) used to calculate the conditional ESA response, we construct the bath noise for the corresponding absorption calculation as
\begin{equation*}
\widetilde z_{j,m}^{*}(u)=z_{j,m}^{*}(t_2+u),
\qquad 0\leq u\leq t_3.
\end{equation*}
By matching the bath noise, the statistical fluctuations common to the GSB and ESA contributions cancel before ensemble averaging. Thus, we can resolve a small difference between two large contributions using fewer trajectories than would be required to sample the two contributions independently.

Even with matched bath noise, the statistical variance associated with uniform sampling of the third excitation can increase substantially with aggregate size. For a given stochastic trajectory, the dominant contributions to the paired GSB--ESA response arise from third excitations in the vicinity of the previous excitation. As the aggregate size increases, the probability of a uniform distribution sampling these pigments decreases. Furthermore, truncation of the hierarchy and independent construction of the adaptive bases can introduce different errors in the absorption and conditional ESA calculations leading to incomplete cancellation for single trajectories at longer detection times. Thus, the number of trajectories required to achieve a fixed statistical precision can increase with aggregate size even when the computational cost per trajectory is size-invariant.

\subsubsection{Self-guided sampling of the third excitation}
\label{sec:sampling-limits}

We exploit the localization of individual stochastic wave functions to reduce the statistical variance of the paired GSB--ESA response. For each conditional ESA trajectory, we identify the pigment with the largest population ($c$) at the end of the waiting time and restrict the third excitation to a finite window of half-width $h$ centered on pigment $c$. We refer to this approach as self-guided ESA sampling (Appendix~\ref{app:sampling}).

A relatively small excitation window captures the dominant contributions to the paired GSB--ESA response. For homogeneous chains of 10 and 80 pigments, we examine the convergence of the paired response with increasing excitation window size at waiting times of 1 and 3~ps (Table~\ref{tab:esa-window-convergence}). Restricting the third excitation to the most populated pigment alone results in a relative squared error of 66--75\%, which decreases to 1--7\% upon including the nearest neighbors. For $h=2$, the estimated relative squared difference is consistent with zero at both waiting times using all pigments as the reference for the ten-pigment chain and a wider excitation window ($h=6$) for the 80-pigment chain. We therefore use $h=2$ in the following comparison of uniform and self-guided sampling.

The relative variance of the paired GSB--ESA response determines the number of trajectories required to achieve a fixed statistical precision. For a fixed first-excitation pigment ($b$), we consider the contribution to the total response given by
\begin{equation}
 \Delta_b(t_3)=\sum_q\bigl[A_q(t_3)-B_{\mathrm{ESA},bq}(t_2,t_3)\bigr].
 \label{eq:paired-site-sum}
\end{equation}
We estimate the paired GSB--ESA response by averaging over $M_b$ independent stochastic trajectories,
\begin{equation}
 \Delta_b(t_3)=\frac{1}{M_b}\sum_{m=1}^{M_b}X_m(t_3), \label{Eq:ens_avg_ESA_GSB}
\end{equation}
where $X_m(t_3)$ is the contribution of the $m$th stochastic trajectory. For uniform sampling of $L$ distinct pigments, we obtain
\begin{equation}
    X_m(t_3)=(N/L)\sum_{q\in\mathcal Q_m}\mathfrak d_{bq}^{(m)}(t_3),
    \label{eq:uniform-site-estimator}
\end{equation}
where $\mathcal Q_m$ is the set of sampled pigments and
\begin{equation}
    \mathfrak d_{bq}^{(m)}(t_3)=\mathfrak A_q(t_3;\widetilde{\mathbf z}_m^*)-\mathfrak B_{\mathrm{ESA},bq}(t_2,t_3;\mathbf z_m^*)
\end{equation}
is the matched-noise difference in Eq.~\eqref{eq:n500-paired-reconstruction}. For self-guided sampling, the estimate is
\begin{equation}
    X_m(t_3)=\sum_{q\in\mathcal W_h^{(m)}}\mathfrak d_{bq}^{(m)}(t_3),
\end{equation}
where $\mathcal W_h^{(m)}$ is the excitation window associated with the $m$th trajectory [Eq.~\eqref{eq:self-guided-window}].
To quantify the statistical fluctuations across trajectories, we suppress the trajectory index $m$ and define the relative variance
\begin{equation}
 r(T)=\frac{\sum_{t_3<T}\mathrm{Var}[X(t_3)]}{\sum_{t_3<T}|\mathbb E[X(t_3)]|^2},
 \label{eq:relative-variance}
\end{equation}
where $T$ is the maximum detection time. Thus, the number of independent trajectories required to achieve a relative root-mean-square statistical error $\epsilon$ is $M_b=r(T)/\epsilon^2$. For uniform sampling, we exploit the availability of contributions from all $N$ pigments to evaluate the variance associated with the random selection of third-excitation pigments analytically (Appendix~\ref{app:paired-variance}).

\begin{figure}
\centering
\includegraphics[width=3.37in]{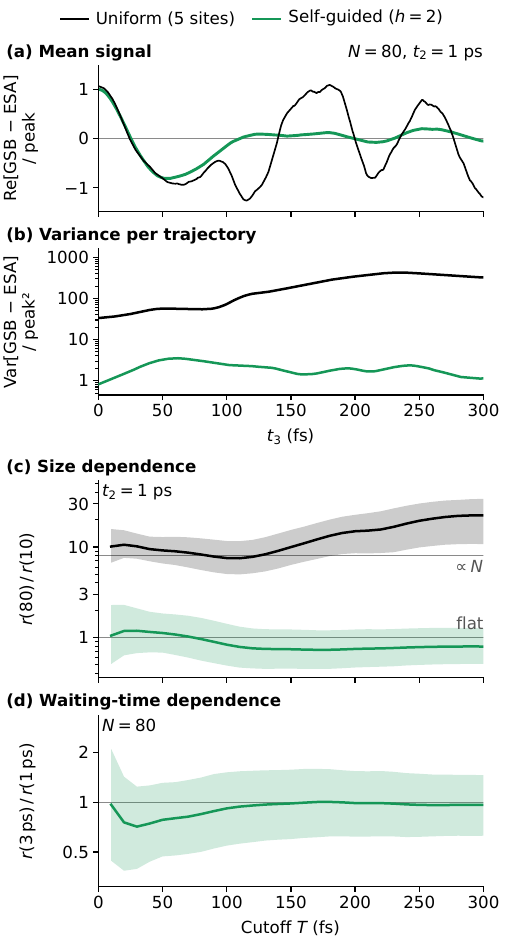}
\caption{\textbf{Self-guided ESA sampling reduces the variance of the paired GSB--ESA response.} For each aggregate size and waiting time, we compare uniform sampling of five distinct sites per trajectory (black) with self-guided sampling using $h=2$ (green), using the same 100 independent trajectories with $b$ at the chain center. (a) Real part of $\Delta_b$ for $N=80$ and $t_2=1~\mathrm{ps}$, normalized by the peak magnitude of the self-guided response. (b) Variance per trajectory normalized by the squared peak magnitude in (a). (c) Relative variance ratio $r(80)/r(10)$ at $t_2=1~\mathrm{ps}$. Gray lines indicate constant and linear scaling with $N$. (d) Self-guided relative variance ratio $r(3~\mathrm{ps})/r(1~\mathrm{ps})$ for $N=80$. Bootstrap intervals use 2,000 replicates. Model parameters follow Fig.~\ref{fig:n10-factorization}, with $\nu_{\max}=20$, $\delta_a=10^{-4}$, $\delta_s=10^{-5}$, and $dt=0.5~\mathrm{fs}$.}
\label{fig:sampling-variance}
\end{figure}

Self-guided ESA sampling substantially reduces the statistical variance of the paired GSB--ESA response [Fig.~\ref{fig:sampling-variance}(a,b)]. For an 80-pigment homogeneous chain at $t_2=1~\mathrm{ps}$, we compare uniform sampling of five third-excitation pigments (black line) with self-guided sampling using an excitation window of five pigments (green line). While the two calculations yield similar responses at short detection times, the statistical fluctuations associated with uniform sampling become comparable to the peak amplitude of the response at longer detection times [Fig.~\ref{fig:sampling-variance}(a)]. At $t_3=300~\mathrm{fs}$, self-guided sampling reduces the variance per trajectory by more than two orders of magnitude [Fig.~\ref{fig:sampling-variance}(b)].

The number of trajectories required to achieve a fixed statistical precision using self-guided ESA sampling is approximately independent of aggregate size and waiting time for the homogeneous chains studied here. For uniform sampling, increasing the aggregate size from 10 to 80 pigments at $t_2=1~\mathrm{ps}$ increases the relative variance by a factor of approximately 8 for $T=100~\mathrm{fs}$ and 22 for $T=300~\mathrm{fs}$ [black line in Fig.~\ref{fig:sampling-variance}(c)]. For self-guided sampling, however, the relative variance remains approximately unchanged over the entire range of detection times [green line in Fig.~\ref{fig:sampling-variance}(c)]. Similarly, increasing the waiting time from 1 to 3~ps has little effect on the relative variance of self-guided sampling for the 80-pigment chain [Fig.~\ref{fig:sampling-variance}(d)].

Thus, by combining self-guided sampling with size-invariant propagation of individual stochastic trajectories, we can achieve $\mathcal{O}(1)$ scaling for the calculation of the paired GSB--ESA response at fixed statistical precision.

\subsection{Long-time spectroscopy of a mesoscale aggregate}
\label{sec:n1000-factorized-spectra}

\begin{figure}
\centering\includegraphics[width=\columnwidth,height=.68\textheight,keepaspectratio]{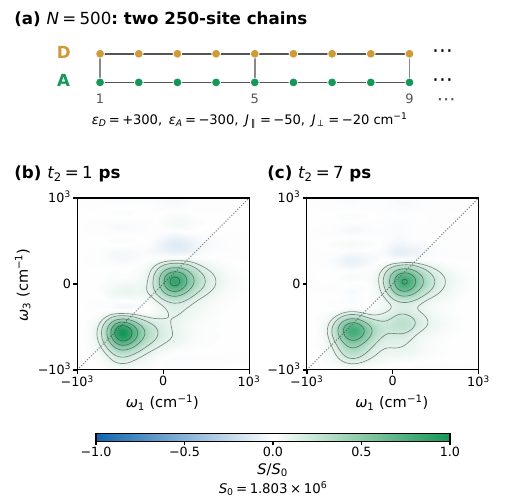}
\caption{\textbf{Two-dimensional spectra of a 500-site donor--acceptor aggregate.} (a) Two open 250-site chains with interchain couplings at every fourth position. (b,c) Real rephasing plus non-rephasing total spectra at $t_2=1$ and $7~\mathrm{ps}$ on a shared scale $S/S_0$. Here $S_0=1.803\times10^6$ is the maximum absolute signal in the $1~\mathrm{ps}$ spectrum over the displayed frequency range and is used for both waiting times. The spectra were calculated using 20{,}000 trajectories per waiting time. SE and ESA trajectories use $\nu_{\max}=20$, $dt=0.5~\mathrm{fs}$, $\delta_a=10^{-4}$, and $\delta_s=10^{-5}$; matched absorption uses $\delta_a=3\times10^{-6}$ and $\delta_s=3\times10^{-7}$. We apply a cosine apodization window of 120~fs along $t_3$. Bath parameters are $\lambda=100~\mathrm{cm}^{-1}$, $\gamma=50~\mathrm{cm}^{-1}$ and $T=295~\mathrm K$.}
\label{fig:n1000-factorized-spectra}
\end{figure}

Using the LP and LC approximations, we can calculate the two-dimensional electronic spectra of a 500-pigment donor--acceptor aggregate at waiting times of $1$ and $7~\mathrm{ps}$ [Fig.~\ref{fig:n1000-factorized-spectra}]. Our model consists of two chains of 250 pigments with an energy difference of $600~\mathrm{cm}^{-1}$ between the donor and acceptor site energies. We couple the two chains at every fourth pigment [Fig.~\ref{fig:n1000-factorized-spectra}(a)] so that even within a chain, pigments differ in their proximity to a donor--acceptor coupling.

The computational advantage of the method developed in this work arises from combining lower-order factorization, stochastic sampling, and adaptive propagation. The factorization of the third-order response allows us to use the same first-order absorption correlation functions at both waiting times. For each waiting time, we use the same conditional SE and ESA responses to calculate the rephasing and nonrephasing contributions to the absorptive spectrum. We uniformly sample the third-excitation pigment ($q$) and use the same realization of the bath noise during $t_3$ for the corresponding absorption and conditional ESA calculations (Sec.~\ref{sec:matched-noise-gsb-esa}). The spectrum at each waiting time was calculated using 20{,}000 trajectories.

Excited-state evolution during the waiting time can change the balance of spectroscopic features associated with donor and acceptor excitations. At both waiting times, the two dominant peaks correspond to excitation and detection on the same chain. The spectra clearly show the presence of the dynamic Stokes shift that causes the `diagonal peaks' to appear shifted below the diagonal. The amplitude of the donor--acceptor cross peak also increases with increased waiting time from $1$ to $7~\mathrm{ps}$ [Fig.~\ref{fig:n1000-factorized-spectra}(b,c)].

\section{Conclusions}

In this work, we have developed a size-invariant framework for calculating the third-order optical response of extended molecular aggregates. We exploit the exact cancellation of nonlocal contributions among GSB, SE, and ESA in the uncoupled limit to restrict subsequent excitations in coupled aggregates to a finite window around the first-excitation pigment. By combining excitation-operator decomposition, DadHOPS, and Monte Carlo sampling, we find that at a waiting time of 100 fs the average propagation time per trajectory shows size-invariant scaling for sufficiently large aggregates.

Energy transfer during the waiting time ($t_2$) increases the required size of the excitation window centered on the first-excitation pigment. At sufficiently long waiting times, however, we can exploit the decay of correlations between the initial optical coherence and the subsequent system--bath dynamics to factorize the third-order response into products of lower-order response functions. Combining the factorization with Monte Carlo sampling of the third excitation in ESA removes the need for a finite excitation window. Even with matched bath noise, however, the statistical variance associated with uniform sampling of the third excitation can increase substantially with aggregate size.

We exploit the localization of individual stochastic wave functions to reduce the statistical variance of the paired GSB--ESA response. Although the excitation can travel a considerable distance during the waiting time, individual stochastic wave functions can remain localized. We therefore introduce a self-guided sampling scheme in which we restrict the third excitation in ESA to a finite window centered on the most populated pigment in each trajectory at the end of the waiting time. For the homogeneous chains studied here, the number of trajectories required to achieve a fixed statistical precision is approximately independent of both aggregate size and waiting time. Thus, by combining self-guided sampling with size-invariant propagation of individual stochastic trajectories, we can achieve $\mathcal{O}(1)$ scaling for the calculation of the paired GSB--ESA response at fixed statistical precision.

The formalism developed here, in combination with our open-source MesoHOPS library,\cite{Citty2024} provides the spectroscopy community with a computational tool for simulating two-dimensional electronic spectra of mesoscale molecular aggregates. Looking forward, we are interested in extending both the complexity of the molecular materials we can describe and the range of nonlinear spectroscopies we can simulate. For example, combining excitation-operator decomposition and Monte Carlo sampling with tensor network approaches to HOPS would allow us to efficiently describe the structured vibrational environments of pigments in photosynthetic antenna complexes. Furthermore, the ability to resolve the third-order response into contributions from individual excitation sites provides a unique opportunity to simulate spatially resolved nonlinear spectroscopies. Recent experimental measurements have revealed how the mesoscale organization of materials influences processes ranging from exciton diffusion in conjugated polymers\cite{Sneyd2021} to charge transport across grain boundaries in hybrid perovskites.\cite{Snaider2018} Understanding the mechanisms underlying these observations will require computational tools capable of simulating the corresponding nonlinear spectra on the length and time scales of energy and charge transport.

\begin{acknowledgments}
The authors thank Dr. Jacob K. Lynd for reviewing the scripts used to generate the figures and Dr. Ritesh Pant for reviewing the manuscript.
This material is based upon work supported by the U.S. National Science Foundation under CAREER Award No.~CHE-2341178.
This research was funded in part by a grant from The Welch Foundation (F-2207-20240404).
This material is based upon work supported by the U.S. Department of
Energy, Office of Science, Office of Advanced Scientific Computing Research, Department of
Energy Computational Science Graduate Fellowship under Award Number DE-SC0025528.
The authors acknowledge the Texas Advanced Computing Center (TACC) at The University of Texas at Austin for providing computational resources for this work.
\end{acknowledgments}

\section*{Author declarations}

\subsection*{Conflict of interest}
The authors have no conflicts to disclose.

\subsection*{Author contributions}

\textbf{Tarun Gera:} Conceptualization (equal); Data curation (lead);
Formal analysis (lead); Investigation (lead); Methodology (equal);
Project administration (equal); Software (equal); Validation (lead);
Visualization (lead); Writing -- original draft (lead);
Writing -- review and editing (equal).

\textbf{Alexia Hartzell:} Data curation (supporting); Software (equal);
Validation (supporting); Visualization (supporting);
Writing -- review and editing (supporting).

\textbf{Nicholas Covalsen:} Data curation (supporting); Software (equal);
Validation (supporting); Writing -- review and editing (supporting).

\textbf{Doran I. G. B. Raccah:} Conceptualization (equal);
Formal analysis (supporting); Funding acquisition (lead);
Investigation (supporting); Methodology (equal);
Project administration (equal); Software (supporting);
Supervision (lead); Validation (supporting); Visualization (supporting);
Writing -- original draft (supporting);
Writing -- review and editing (equal).

\section*{Data availability}
The data underlying the figures, together with the simulation,
analysis, and plotting scripts used in this work, are available
on Zenodo.\cite{Gera2026Zenodo}

\section*{Disclaimer}
This report was prepared as an account of work sponsored by an agency of the
United States Government. Neither the United States Government nor any agency thereof, nor
any of their employees, makes any warranty, express or implied, or assumes any legal liability
or responsibility for the accuracy, completeness, or usefulness of any information, apparatus,
product, or process disclosed, or represents that its use would not infringe privately owned
rights. Reference herein to any specific commercial product, process, or service by trade name,
trademark, manufacturer, or otherwise does not necessarily constitute or imply its
endorsement, recommendation, or favoring by the United States Government or any agency
thereof. The views and opinions of authors expressed herein do not necessarily state or reflect
those of the United States Government or any agency thereof.

\appendix

\section{Waiting-time dependence of the factorization error}\label{app:linear-product}

\begin{figure}
\centering
\includegraphics[width=3.37in]{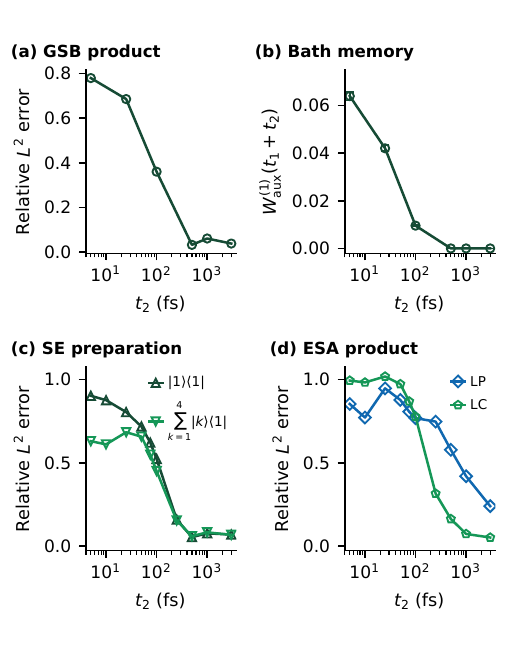}
\caption[Waiting-time dependence of the factorization error]{
\textbf{The accuracy of the factorized response depends on the initial doorway and the subsequent excited-state dynamics.}
(a) Relative error of the GSB linear product for $b=k=1$. We average the GSB response over 5,000 trajectories.
(b) Trajectory average of $W_{\mathrm{aux}}^{(1)}(t_1+t_2)$ [Eq.~\eqref{eq:gsb-overlap-memory}] immediately before the third interaction. We average the auxiliary weight over 1,000 trajectories.
(c) Relative error of the conditional SE response initialized with $\ketbra{1}{1}$ or $\sum_{k=1}^{4}\ketbra{k}{1}$.
(d) Relative error of the LP and LC approximations for ESA with $b=q=1$. For both SE and ESA, the third-order reference includes all second-excitation pigments. We calculate the relative errors using Eq.~\eqref{eq:factorization-error}. Model parameters are those of Fig.~\ref{fig:n10-factorization}, with zero static disorder, $\nu_{\max}=20$, $\delta_a=10^{-4}$, and $\delta_s=10^{-5}$.}
\label{fig:waiting-time-factorization}
\end{figure}

For the ten-pigment chain calculated in Fig.~\ref{fig:n10-factorization}d, the relative errors in the factorized GSB, SE, and ESA responses decrease with increasing waiting time. To understand the origin of this waiting-time dependence, we examine the influence of the bath displacement and electronic coherences generated during the initial coherence interval on the GSB and SE responses, respectively [Fig.~\ref{fig:waiting-time-factorization}(a--c)]. For ESA, we compare the linear and linear conditional products [Fig.~\ref{fig:waiting-time-factorization}(d)].

For the local GSB response, the error in the linear product (LP) approximation decreases with the weight of the auxiliary wave functions associated with the initially excited pigment [Fig.~\ref{fig:waiting-time-factorization}(a,b)]. Although the second light--matter interaction returns the system to the electronic ground state, the auxiliary wave functions retain information about the bath displacement generated during the initial coherence interval. To characterize the decay of the bath displacement, we calculate the sum of the squared norms of the auxiliary wave functions with nonzero hierarchy indices confined to the initially excited pigment $b$,
\begin{equation}
W_{\mathrm{aux}}^{(b)}(t)=
\sum_{\boldsymbol\nu:\,\mathcal{S}({\boldsymbol\nu})=\{b\}}
\|\widetilde\psi_t^{(\boldsymbol\nu)}\|^2,
\label{eq:gsb-overlap-memory}
\end{equation}
where $\mathcal{S}(\boldsymbol\nu)$ is the set of pigments $n$ for which at least one hierarchy index $\nu_{n,j_n}$ is nonzero. For $b=k=1$, the trajectory average of $W_{\mathrm{aux}}^{(1)}(t_1+t_2)$, evaluated immediately before the third interaction, decreases on a timescale similar to that of the LP error [Fig.~\ref{fig:waiting-time-factorization}(a,b)], consistent with the decay of bath-mediated correlations between the two optical coherence intervals.

Electronic coherences neglected by the LC approximation contribute to the SE response at short waiting times [Fig.~\ref{fig:waiting-time-factorization}(c)]. To examine their contribution, we augment the projected doorway $\mathcal P D_1(t_1)$ with an approximation to the electronic coherences in $\mathcal Q D_1(t_1)$ [Eq.~\eqref{eq:doorway-remainder}]. We replace the electronic part of the reference state, $\ketbra{1}{1}$, with $\sum_{k=1}^{4}\ketbra{k}{1}$, retaining the ground-state equilibrium bath and the same absorption correlation function $A_1^*(t_1)$. We compare both approximations with the third-order SE response for $b=1$ summed over all ten second-excitation pigments. Including the three additional coherences reduces the relative error from 90\% to 63\% at $t_2=5$~fs. By $t_2=250$~fs, the two errors are nearly identical, consistent with the dephasing of electronic coherences during the waiting time.

The ESA response remains sensitive to the excited-state dynamics of the projected doorway even at long waiting times [Fig.~\ref{fig:waiting-time-factorization}(d)]. For $b=q=1$, we compare the LC approximation $A_1^*(t_1)B_{\mathrm{ESA},11}(t_2,t_3)$ with the LP approximation $A_1^*(t_1)A_1(t_3)$. In the LC approximation, we propagate the projected doorway $\mathcal P D_1(t_1)$ during the waiting time before applying the third excitation operator. As a consequence, the third interaction can excite pigment 1 only if the initial excitation has moved to another pigment during $t_2$, whereas the LP approximation describes absorption from the electronic ground state for any waiting time. At $t_2=1000$~fs, retaining the excited-state dynamics reduces the relative error from 42\% to 7\%. Moreover, applying the LP approximation to both GSB and ESA imposes an exact cancellation between the selected pathway contributions at all waiting times (Appendix~\ref{app:total-validation}).

\section{Convergence of the total third-order response}
\label{app:total-validation}

Convergence of the individual GSB, SE, and ESA pathways does not guarantee convergence of the total third-order spectrum. In extended molecular aggregates, the individual pathway contributions can be substantially larger than their sum due to the cancellation between pathways. Consequently, small relative errors in the individual pathways can lead to large relative errors in the total spectrum.

To illustrate this point, we denote the signed contribution of each pathway by $\mathcal R_X$, with $\mathcal R_{\mathrm{GSB}}=r^{(\mathrm I)}$, $\mathcal R_{\mathrm{SE}}=r^{(\mathrm{II})}$, and $\mathcal R_{\mathrm{ESA}}=-r^{(\mathrm{III})}$. For an error $\delta\mathcal R_X$ in each pathway, the relative error in the total response is
\begin{equation}
 \varepsilon_{\mathrm{sum}}=
 \frac{\|\delta\mathcal R_{\mathrm{GSB}}+
 \delta\mathcal R_{\mathrm{SE}}+\delta\mathcal R_{\mathrm{ESA}}\|_2}
 {\|\mathcal R_{\mathrm{GSB}}+\mathcal R_{\mathrm{SE}}+
 \mathcal R_{\mathrm{ESA}}\|_2}.
 \label{eq:total-error-cancellation}
\end{equation}
The cancellation between pathway contributions in the denominator need not be accompanied by a corresponding cancellation between the errors in the numerator. We therefore recommend assessing both numerical and statistical convergence directly on the total third-order spectrum.

The importance of accurately describing the cancellation between pathways also extends to the approximations introduced in Sec.~\ref{sec:n10-factorization}. To examine the effect of the LP and LC approximations on this cancellation, we consider the sum of the three pathway contributions examined individually in Appendix~\ref{app:linear-product}. For the ten-pigment chain, we calculate the third-order reference
\begin{equation}
 \mathcal L^{\mathrm{exact}}=
 r_{\{\mathbf 1|\mathbf 1\}}^{(\mathrm I)}+
 r_{\{\mathbf 1|\mathbf S\}}^{(\mathrm{II})}-
 r_{\{\mathbf 1|\mathbf S|\mathbf 1\}}^{(\mathrm{III})}.
 \label{eq:local-pathway-sum}
\end{equation}
where $\mathbf S=\{1,\ldots,10\}$ includes all second-excitation pigments for the SE and ESA pathways. To isolate the effect of the excited-state dynamics on ESA, we use the LP approximation for GSB and the LC approximation for SE in both calculations.

Applying the LP approximation to ESA leads to an exact cancellation of the GSB and ESA contributions at all waiting times. Both contributions are given by the product of absorption correlation functions $A_1^*(t_1)A_1(t_3)$ and enter the third-order response with opposite signs. Consequently, only the SE contribution remains,
\begin{equation}
 \mathcal L^{\mathrm{LP}}=A_1^*(t_1)B_{\mathrm{SE},1}(t_2,t_3).
 \label{eq:local-linear-products}
\end{equation}

In the LC approximation, we retain the excited-state dynamics during the waiting time, giving
\begin{equation}
 \begin{aligned}
 \mathcal L^{\mathrm{LC}}&=\mathcal L^{\mathrm{LP}}\\
 &\quad +A_1^*(t_1)\left[A_1(t_3)-B_{\mathrm{ESA},11}(t_2,t_3)\right].
 \end{aligned}
 \label{eq:local-conditional-sum}
\end{equation}
The second term in Eq.~\eqref{eq:local-conditional-sum} is the difference between the GSB and ESA contributions that we sample directly in Sec.~\ref{sec:matched-noise-gsb-esa}.

\begin{figure}
\centering
\includegraphics[width=3.37in]{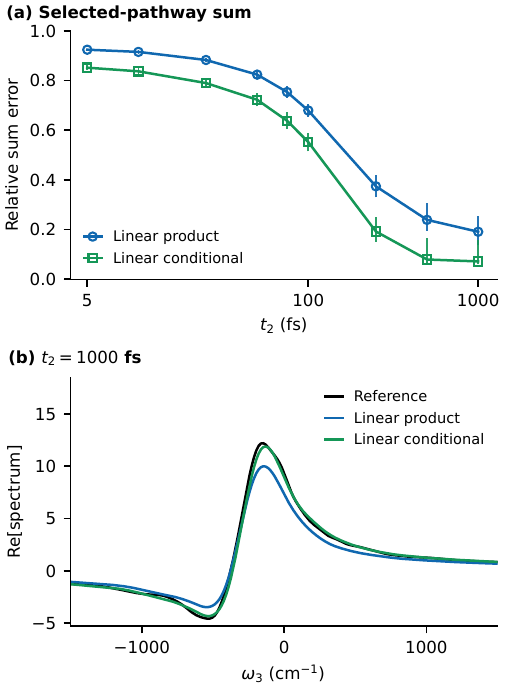}
\caption[Effect of the ESA approximation on the sum of the three pathway contributions]{\textbf{Retaining the excited-state dynamics in ESA improves the accuracy of the sum of the three pathway contributions.}
(a) Relative error [Eq.~\eqref{eq:factorization-error}] in the sum of the pathway contributions defined in Eq.~\eqref{eq:local-pathway-sum}, using the LP (blue circles) or LC (green squares) approximation for ESA. Both calculations use the LP approximation for GSB and the LC approximation for SE. Error bars indicate the 2.5th and 97.5th percentiles of 500 bootstrap resamples, treating the input ensembles as independent.
(b) Real part of the spectrum at $t_1=48$~fs and $t_2=1000$~fs for the third-order reference (black), LP (blue), and LC (green) approximations. We average each response over 5,000 trajectories, with the exception of the third-order SE response at $t_2=5,25,$ and $100$~fs (20,000 trajectories) and the third-order SE and ESA responses at $t_2\geq250$~fs (40,000 trajectories each). Model parameters are those of Fig.~\ref{fig:n10-factorization}.}
\label{fig:product-total-counterexample}
\end{figure}

The incomplete cancellation between GSB and ESA makes an appreciable contribution to the spectrum even at long waiting times. At $t_2=1000$~fs, retaining the excited-state dynamics in ESA reduces the relative error in the sum of the three pathway contributions from 19\% to 7\% [Fig.~\ref{fig:product-total-counterexample}(a)]. The LP approximation underestimates the magnitude of both the positive and negative features of the spectrum, whereas the LC approximation reproduces both features in close agreement with the third-order calculation [Fig.~\ref{fig:product-total-counterexample}(b)].

\section{Self-guided ESA sampling}
\label{app:sampling}\label{app:paired-guided}

\subsection{Selection of the third-excitation pigments}

In self-guided ESA sampling, we use the spatial distribution of the excitation at the end of the waiting time to select the third-excitation pigments for each stochastic trajectory. In contrast to the excitation window introduced in Sec.~\ref{sec:finite-range}, which is centered on the first-excitation pigment ($b$), the center of the self-guided window can change as the excitation moves away from pigment $b$ during $t_2$.

In the LC approximation, we initialize each conditional ESA trajectory from $\ketbra{b}{b}$. Immediately before the third excitation, we calculate the normalized population of pigment $n$,
\begin{equation}
 P_n(\mathbf z^*)=\frac{|\psi_n(t_2;\mathbf z^*)|^2}{\sum_{n'}|\psi_{n'}(t_2;\mathbf z^*)|^2},
 \label{eq:trajectory-populations}
\end{equation}

where $\psi_n(t_2;\mathbf z^*)$ is the amplitude of the physical ket on pigment $n$. For a linear chain, we include all pigments within $h$ sites of the most populated pigment, $c(\mathbf z^*)=\arg\max_n P_n(\mathbf z^*)$,
\begin{equation}
 \mathcal W_h(\mathbf z^*)=\{q:|q-c(\mathbf z^*)|\leq h\},
 \label{eq:self-guided-window}
\end{equation}
restricted to the pigments in the chain.

For each pigment in the excitation window, we calculate the difference between the absorption and conditional ESA responses using matched bath noise (Sec.~\ref{sec:matched-noise-gsb-esa}). Averaging over $M_b$ independent trajectories, we obtain

\begin{equation}
 \Delta_b^{(h)}(t_3)=\frac{1}{M_b}\sum_{m=1}^{M_b}\sum_{q\in\mathcal W_h^{(m)}}\mathfrak d_{bq}^{(m)}(t_3).
 \label{eq:self-guided-estimator}
\end{equation}

Increasing the number of trajectories reduces the statistical uncertainty in $\Delta_b^{(h)}(t_3)$. To determine the contribution of the pigments excluded from the sum, however, we vary the width of the excitation window.

\subsection{Convergence with excitation-window size}

We examine the convergence of the paired GSB--ESA response with increasing window size for homogeneous chains of 10 and 80 pigments at waiting times of 1 and 3~ps (Table~\ref{tab:esa-window-convergence}). For each chain length and waiting time, we propagate 100 independent conditional ESA trajectories from the central pigment ($b=N/2$) and calculate the matched GSB and ESA contributions separately for every third-excitation pigment $q$. Thus, we can compare different excitation windows using the same ensemble of trajectories.

\begin{table}[!tb]
\caption[Convergence of the paired GSB--ESA response with excitation-window size]{Estimated relative squared difference $\epsilon_h^2$ (\%) in the paired GSB--ESA response over the 300~fs detection interval. The reference includes all pigments for $N=10$ and the pigments within $h=6$ of the most populated pigment for $N=80$. Uncertainties denote one bootstrap standard error from 2,000 resamples of complete trajectories.}
\label{tab:esa-window-convergence}
\centering
\small
\setlength{\tabcolsep}{3pt}
\begin{tabular}{@{}lcccc@{}}
\toprule
 & \multicolumn{2}{c}{$N=10$} & \multicolumn{2}{c}{$N=80$}\\
\cmidrule(lr){2-3}\cmidrule(lr){4-5}
$t_2$ (ps) & 1 & 3 & 1 & 3\\
\midrule
$h=0$ & $72.9\pm7.8$ & $69.5\pm7.5$ & $74.5\pm7.6$ & $65.6\pm9.1$\\
$h=1$ & $3.1\pm4.3$ & $2.4\pm3.7$ & $6.6\pm5.1$ & $0.9\pm4.1$\\
$h=2$ & $-1.3\pm2.8$ & $-1.0\pm2.1$ & $0.2\pm3.9$ & $-1.5\pm3.3$\\
\bottomrule
\end{tabular}
\end{table}

For the ten-pigment chain, we calculate the reference response by summing over all third-excitation pigments. As discussed in Sec.~\ref{sec:matched-noise-gsb-esa}, truncation of the hierarchy and independent construction of the adaptive bases can introduce different numerical errors in the absorption and conditional ESA calculations. For the 80-pigment chain, we attribute the large statistical uncertainty in the full sum to the accumulation of these numerical errors in the cancellation of GSB and ESA contributions from distant pigments. We therefore compare the results for $h=0$, 1, and 2 with those obtained using a wider excitation window ($h=6$).

We quantify the change in the paired response using the relative squared difference
\begin{equation}
 \epsilon_h^2=\frac{\left\|\Delta_b^{\mathrm{ref}}-\Delta_b^{(h)}\right\|_2^2}{\left\|\Delta_b^{\mathrm{ref}}\right\|_2^2}.
 \label{eq:window-squared-error}
\end{equation}
We evaluate both norms over the full 300~fs detection interval using the complex time-domain response. Statistical fluctuations introduce a positive bias in the squared norm of a finite-ensemble average. For an ensemble-averaged response $F(t_3)=\mathbb E[F_m(t_3)]$, where $F_m(t_3)$ is the contribution of the $m$th stochastic trajectory, we obtain

\begin{equation*}
 \left\|\frac{1}{M_b}\sum_{m=1}^{M_b}F_m\right\|_2^2
 =\frac{1}{M_b^2}\sum_{m,n}\sum_{t_3}F_m^*(t_3)F_n(t_3).
\end{equation*}

For statistically independent trajectories ($m\ne n$), the ensemble average of $F_m^*(t_3)F_n(t_3)$ is $|F(t_3)|^2$, while for $m=n$ it includes an additional contribution from the variance of $F_m(t_3)$. Thus, we eliminate this bias by averaging over the $M_b(M_b-1)$ pairs of distinct trajectories,

\begin{equation}
 \|F\|_2^2\approx
 \frac{1}{M_b(M_b-1)}
 \sum_{m\ne n}\sum_{t_3} F_m^*(t_3)F_n(t_3).
 \label{eq:distinct-trajectory-norm}
\end{equation}

We use this expression to evaluate both squared norms in Eq.~\eqref{eq:window-squared-error}. For small differences between the two responses, statistical fluctuations can result in negative estimates of $\epsilon_h^2$.

Including the nearest neighbors of the most populated pigment reduces the estimated relative squared difference from 66--75\% to 1--7\% (Table~\ref{tab:esa-window-convergence}). At both waiting times, we resolve no further change in the paired response upon increasing the window from $h=2$ to all pigments for the ten-pigment chain or from $h=2$ to $h=6$ for the 80-pigment chain. We therefore use $h=2$ in Fig.~\ref{fig:sampling-variance}.

\subsection{Variance of the paired GSB--ESA response}
\label{app:paired-variance}

To determine how the statistical variance of the paired GSB--ESA response depends on aggregate size, we compare homogeneous chains of $N=10$ and 80 pigments at a waiting time of $t_2=1~\mathrm{ps}$ [Fig.~\ref{fig:sampling-variance}(c)]. For each chain, we calculate the contributions from all $N$ third-excitation pigments for 100 independent realizations of the bath noise.

For uniform sampling of five distinct third-excitation pigments ($L=5$), both the realization of the bath noise ($\mathbf z^*$) and the choice of third-excitation pigments ($\mathcal Q$) contribute to the variance of $X(t_3)$. To evaluate $\mathrm{Var}[X(t_3)]$ in Eq.~\eqref{eq:relative-variance}, we separate these contributions using the law of total variance,

\begin{equation}
\begin{aligned}
\mathrm{Var}[X(t_3)] &=
\mathrm{Var}_{\mathbf z^*}\!\left[\mathbb E_{\mathcal Q}[X(t_3)\mid\mathbf z^*]\right]\\
&\quad+\mathbb E_{\mathbf z^*}\!\left[\mathrm{Var}_{\mathcal Q}[X(t_3)\mid\mathbf z^*]\right].
\end{aligned}
\label{eq:paired-total-variance}
\end{equation}

For a fixed realization of the bath noise, each pigment has a probability $5/N$ of being selected. Thus, the factor of $N/5$ in Eq.~\eqref{eq:uniform-site-estimator} ensures that averaging $X(t_3)$ over all selections of five distinct pigments recovers the sum over all $N$ pigments for that trajectory. The first term in Eq.~\eqref{eq:paired-total-variance} is therefore the variance of this sum across bath realizations. The second term in Eq.~\eqref{eq:paired-total-variance} accounts for the additional variance introduced by sampling only five pigments. For each realization of the bath noise, we use the contributions from all $N$ pigments to evaluate the variance over all possible selections of five distinct pigments analytically. We then average this variance over the 100 bath realizations.

For self-guided sampling, the stochastic wave function at the end of the waiting time determines the excitation window ($h=2$). We therefore calculate the variance of the windowed sum directly across trajectories. For the 80-pigment chain, we repeat this calculation at $t_2=3~\mathrm{ps}$ to examine the waiting-time dependence of the relative variance [Fig.~\ref{fig:sampling-variance}(d)].

\section{Reconstruction of the nonrephasing spectrum}
\label{app:nonrephasing}

In the projected doorway approximation, we can calculate both the rephasing and nonrephasing spectra using the same first-order absorption correlation functions and conditional SE and ESA responses. As discussed in Sec.~\ref{sec:n10-factorization}, the nonrephasing doorway operators are the adjoints of the corresponding rephasing doorway operators. Taking the adjoint complex conjugates the trace of each doorway operator [Eq.~\eqref{eq:doorway-trace}] and leaves the reference states used in the projection unchanged. Thus, replacing $A_b^*(t_1)$ with $A_b(t_1)$ in Eq.~\eqref{eq:lc-total}, we obtain the total nonrephasing response

\begin{align}
 S_{\mathrm{LC}}^{(\mathrm{nr})}
 &=\left[\sum_b A_b(t_1)\right]
   \left[\sum_k A_k(t_3)\right]\nonumber\\
 &\quad+\sum_b A_b(t_1)
 \left[B_{\mathrm{SE},b}(t_2,t_3)
       -B_{\mathrm{ESA},b}(t_2,t_3)\right].
 \label{eq:lc-total-nr}
\end{align}

\begin{figure}
\centering
\includegraphics[width=3.37in]{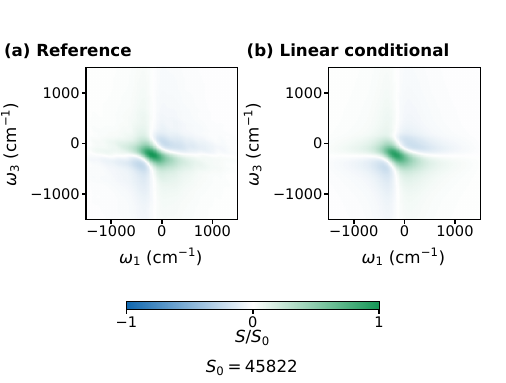}
\caption{\textbf{The same conditional SE and ESA responses used in Fig.~\ref{fig:n10-uniform-total}(c) reproduce the principal features of the nonrephasing spectrum.} Real part of the total nonrephasing spectrum of a ten-pigment chain at $t_2=1~\mathrm{ps}$ calculated using (a) the full third-order response and (b) the LP approximation for GSB and the LC approximation for SE and ESA [Eq.~\eqref{eq:lc-total-nr}]. Both spectra are normalized by the maximum absolute value of the spectrum in (a) over the displayed frequency range. Model parameters are the same as in Fig.~\ref{fig:n10-uniform-total}.}
\label{fig:n10-nr-validation}
\end{figure}

The projected doorway approximation reproduces the principal features of the nonrephasing spectrum of a ten-pigment chain at $t_2=1~\mathrm{ps}$ [Fig.~\ref{fig:n10-nr-validation}]. As in Fig.~\ref{fig:n10-uniform-total}(c), we sum explicitly over the first-excitation pigment ($b$) and uniformly sample a single third-excitation pigment ($q$) for each conditional ESA trajectory. We Fourier transform both the full third-order response and Eq.~\eqref{eq:lc-total-nr} using the nonrephasing kernel $\exp[\ii\omega_1t_1+\ii\omega_3t_3]$ [Eq.~\eqref{eq:absorptive-fourier}]. Over the frequency range $[-1500,1500]~\mathrm{cm}^{-1}$ along both axes, the relative $L_2$ difference between the real parts of the two spectra is $10\%$, comparable to the $11\%$ obtained for the rephasing spectrum [Fig.~\ref{fig:n10-uniform-total}(b,c)].

\bibliography{references}

\end{document}